\documentclass{article}

\usepackage[english]{babel}
\usepackage[a4paper,margin=4cm]{geometry}
\usepackage{microtype}
\usepackage{authblk,comment}

\usepackage{mathtools,amssymb,amsthm,braket,mathdots}

\usepackage{graphicx,xcolor,tikz,subcaption}
\usetikzlibrary{decorations.pathreplacing}

\usepackage{booktabs,makecell,multirow,colortbl,nicematrix}

\newtheorem{theorem}{Theorem}
\newtheorem{lemma}{Lemma}

\DeclarePairedDelimiter\ceil{\lceil}{\rceil}
\DeclarePairedDelimiter\floor{\lfloor}{\rfloor}

\newcommand{\widegraphic}[2][]{%
    \par\noindent
    \makebox[\linewidth][c]{\includegraphics[#1]{#2}}%
    \par
}

\definecolor{burgundy}{HTML}{C00040}

\usepackage[
    colorlinks=true,
    allcolors=burgundy,
    bookmarksnumbered=true
]{hyperref}
\usepackage[capitalize,nameinlink]{cleveref}

\definecolor{Hcol} {rgb}{0.867188, 0.980469, 0.898438}
\definecolor{CNOTcol} {rgb}{0.925781, 0.957031, 0.996094}
\definecolor{CZcol} {rgb}{0.996094, 0.9375, 0.964844}
\definecolor{Scol} {rgb}{0.996094, 0.890625, 0.699219}
\definecolor{Pcol} {rgb}{0.796, 0.6, 0.788}
\definecolor{Htxt}{RGB}{0, 130, 50}       % vert franc (pas fluo)
\definecolor{CNOTtxt}{RGB}{0, 0, 220}     % niveau "blue" de LaTeX
\definecolor{CZtxt}{RGB}{210, 0, 110}     % magenta vif
\definecolor{Stxt}{RGB}{225, 100, 0}      % orange vif
\definecolor{PPtxt}{RGB}{140, 0, 160}     % niveau "purple" de LaTeX

\newcommand{\wire}{\rule[0.35ex]{5pt}{0.5pt}}

\definecolor{AoneTxt}{HTML}{0055FF}
\definecolor{AtwoTxt}{HTML}{009650}
\definecolor{AthreeTxt}{HTML}{F07800}

\newcommand{\Aone}{\ensuremath{\textcolor{AoneTxt}{A_{1}}}}
\newcommand{\Atwo}{\ensuremath{\textcolor{AtwoTxt}{A_{2}}}}
\newcommand{\Athree}{\ensuremath{\textcolor{AthreeTxt}{A_{3}}}}

\renewcommand{\H}{\mathrm{H}}
\renewcommand{\S}{\mathrm{S}}
\newcommand{\CNOT}{\mathrm{CNOT}}
\newcommand{\CZ}{\mathrm{CZ}}
\newcommand{\SWAP}{\mathrm{SWAP}}

\newcommand{\Hlay}{\textcolor{Htxt}{\textnormal{H}}}
\newcommand{\Slay}{\textcolor{Stxt}{\textnormal{S}}}
\newcommand{\CNOTlay}[1][]{\textcolor{CNOTtxt}{\textnormal{CNOT}\ifx\\#1\\\else_{#1}\fi}}
\newcommand{\CZlay}[1][]{\textcolor{CZtxt}{\textnormal{CZ}\ifx\\#1\\\else_{#1}\fi}}
\newcommand{\PPlay}[1][]{\textcolor{PPtxt}{\textnormal{PP}\ifx\\#1\\\else_{#1}\fi}}
\newcommand{\Hfull}{\textcolor{Htxt}{\textbf{H}}}

\newcommand{\block}[3][]{%
  \tikz[baseline=-0.6ex]{%
    \node[draw=black!40, line width=0.3pt, fill=#2,
          rounded corners=2pt, inner sep=2.5pt,
          minimum height=15pt, minimum width=18pt,
          font=\scriptsize\sffamily\bfseries]
         {#3\ifx\\#1\\\else\textsubscript{#1}\fi};}%
}

\newcommand{\Hl}[1][]{\block[#1]{Hcol}{H}\wire}
\newcommand{\CNOTl}[1][]{\block[#1]{CNOTcol}{CX}\wire}
\newcommand{\CZl}[1][]{\block[#1]{CZcol}{CZ}\wire}
\newcommand{\Sl}[1][]{\block[#1]{Scol}{S}\wire}
\newcommand{\PPl}[1][]{\block[#1]{Pcol}{PP}\wire}

\newcommand{\ribbon}[1]{\mbox{\wire #1}}

\newcommand{\opCNii}{\mathrm{CNOT}^{\downarrow}}
\newcommand{\opCNji}{\mathrm{CNOT}^{\uparrow}}
\newcommand{\opSwapP}{\mathrm{SWAP}^{+}}
\newcommand{\opSwapM}{\mathrm{SWAP}^{-}}
\newcommand{\submat}[4]{%
  \ensuremath{\begin{matrix} #1 & #2 \\ #3 & #4 \end{matrix}}%
}
\newcommand{\subId}{\submat{1}{0}{0}{1}}
\newcommand{\subT} {\submat{1}{1}{0}{1}}
\newcommand{\subTl}{\submat{1}{0}{1}{1}}
\newcommand{\subSw}{\submat{0}{1}{1}{0}}
\newcommand{\lblSwap}{\textsf{\small swapped}}
\newcommand{\lblKeep}{\textsf{\small unchanged}}
\newcommand{\subidx}[3]{#1\!\left[\,[#2],\,[#3]\,\right]}
\newcommand{\Uidx}{\subidx{U_1}{i,\,i\!+\!1}{i,\,i\!+\!1}}
\newcommand{\Pidx}{\subidx{P}{i,\,i\!+\!1}{p_i,\,p_{i+1}}}
\newcommand{\labLT}{p_i < p_{i+1}}
\newcommand{\labGT}{p_{i+1} < p_i}
\newcommand{\colAdd}[2]{c_{#1\rightarrow #2}}
\newcommand{\colSw}[2]{c_{#1\leftrightarrow #2}}
\newcommand{\rowAdd}[2]{r_{#1\rightarrow #2}}
\newcommand{\rowSw}[2]{r_{#1\leftrightarrow #2}}
\newcommand{\indu}{\;\Rightarrow\;}
\definecolor{tintA}{HTML}{F7FAFC}
\definecolor{tintB}{HTML}{FFF8F0}

\title{Shallow Cliffords and stabilizer states on the line}
\author[1]{Timothée Goubault de Brugière}
\author[2]{Ali Javadi-Abhari} 
\author[1,3]{Tristan Cam}
\author[1]{Simon Martiel}

\affil[1]{IBM Quantum, IBM France Lab, France}
\affil[2]{IBM Quantum, IBM T.J. Watson Research Center, Yorktown Heights, NY}
\affil[3]{LaBRI, University of Bordeaux, France}
\date{\today}

\begin{document}

\maketitle

\begin{abstract}
    We propose new constructions for Clifford circuit synthesis and stabilizer state preparation when the qubits are connected in a line.
    Our constructions aim at reducing the two-qubit gate depth of circuits which is one of the main sources of error in near-term quantum advantage experiments. 
    For $n$-qubit Clifford operators our construction achieves a depth of $6n$ ($5n$ up to qubit permutation), 
    improving on the previous state-of-the-art result of $7n-4$ by Maslov and Yang. For stabilizer state preparation, our construction achieves a depth of $n+\ceil{n/2}+3$ ($n+3$ up to qubit permutation), 
    improving on the previous best result of $2n-2$ by Maslov and Roetteler. We show numerically that, on random instances, the depth approaches $5n$ and $n+3$, respectively. 
    Our constructions rely on novel circuit rewritings of CNOT$+$CZ circuits.
\end{abstract}

\section{Introduction}

\paragraph{Motivation.} Clifford circuits form one of the most important classes of quantum circuits. 
Generated by the Hadamard, phase and CNOT gates, they stabilize the set of Pauli operators 
and, although they can be simulated efficiently on a classical computer by the Gottesman--Knill theorem \cite{aaronson2004improved}, 
they are ubiquitous across quantum computing. Clifford circuits lie at the heart of quantum error correction, of the encoding and decoding 
circuits of stabilizer codes \cite{gottesman1997stabilizer,devitt2013quantum}, they appear in randomized benchmarking \cite{knill2008randomized}, 
classical shadows \cite{huang2020predicting}, entanglement distillation \cite{bennett1996mixed} and in the preparation of the stabilizer states that serve as resources 
for measurement-based computation and fault tolerance \cite{briegel2009measurement,bartolucci2023fusion}. 
Compiling an arbitrary Clifford operator into a short circuit of elementary gates is therefore a fundamental primitive, 
and any improvement in these constructions has direct benefits across a broad range of quantum algorithms and experiments.

One of the main obstacles to running a quantum circuit is noise, which accumulates with the duration of the computation. A standard proxy for this duration is the depth of the circuit. A physical device implements a fixed gate set, typically made of single-qubit gates together with a single native two-qubit entangling gate that used to be slower to execute.
Nowadays, with the progress of hardware, this two-qubit gate is no longer significantly slower than the single-qubit ones \cite{ibmquantum}.
Nevertheless, for Clifford circuits the number of single-qubit gates between two consecutive two-qubit gates is bounded by a constant,
so the two-qubit gate depth remains a good proxy for the total computation time. Therefore, it remains a good metric to minimize.
On the platforms we target, and in particular on superconducting devices whose native gate is a controlled-$Z$ gate (CZ for short),
a CNOT can be obtained from the native gate using single-qubit gates alone, and hence at no cost in two-qubit-gate depth. We therefore state all our results in terms of the CNOT and its depth.

A second constraint is connectivity: two-qubit gates can only be applied between physically coupled qubits, 
as dictated by the hardware's connectivity graph. The most restrictive and canonical such topology is the line, 
or linear nearest-neighbor (LNN) architecture, in which the qubits lie on a path and gates act only on pairs of neighboring qubits. If efficient LNN synthesis is valuable for the physical circuits of today, it can also be the case for logical-level synthesis in future fault-tolerant devices.
For instance, IBM's proposed fault-tolerant architecture based on bivariate-bicycle codes (so-called ``gross-codes'') is expected to arrange 
its qubits in modules of eleven qubits along a line \cite{yoder2025tour}, so that block versions of LNN synthesis can be used \cite{DBLP:journals/tqc/BrugiereM25}.
In general, one can always meet the connectivity constraints by starting from an all-to-all circuit and inserting 
SWAP networks \cite{DBLP:conf/asplos/LiDX19,zou2024lightsabre}, but this is wasteful. For structured tasks such as Clifford synthesis, 
ad-hoc constructions perform significantly better \cite{DBLP:journals/qic/KissingerG20}.

\paragraph{State-of-the-art.} The synthesis of Clifford operators is classically understood through normal forms: fixed sequences of layers, each of which is a prescribed type of subcircuit. Starting from the eleven-layer form of Aaronson and Gottesman \cite{aaronson2004improved}, a sustained line of work has reduced both the number of layers and the resulting LNN depth \cite{DBLP:journals/tit/MaslovR18, DBLP:journals/quantum/DuncanKPW20, DBLP:journals/tit/BravyiM21, maslov2023cnot, DBLP:journals/quantum/BrugiereMV25}, bringing the LNN two-qubit depth down from $25n$ to roughly $7n$. These depths are obtained by composing two constructions: the CNOT-layer construction of Kutin, Moulton and Smithline \cite{DBLP:journals/cjtcs/KutinMS07}, which realizes any linear reversible operator in LNN depth $5n$, and the CZ-layer construction of Maslov and Roetteler \cite{DBLP:journals/tit/MaslovR18}, which realizes any CZ circuit in CNOT-depth $2n+2$ up to a reversal of the qubits. This technique can also be used for stabilizer state preparation, except that four CNOT layers are redundant and can be removed, yielding a CNOT-depth of $2n-2$. To the best of our knowledge, this is currently the best known method on an LNN architecture. Other methods targeting different cost metrics or architectures exist \cite{maslov2026shallow,maslov2022depth,winderl2023architecture}, though they fall outside the scope of this paper.

\paragraph{Our results.} Our contributions are the following.
 \begin{itemize}
     \item We give a construction that implements any $n$-qubit Clifford operator in CNOT-depth at most $6n$ ($5n$ up to a permutation of the qubits), improving on the previous best of $7n-4$.
     \item We give a construction that prepares any $n$-qubit stabilizer state in CNOT-depth at most $n + \ceil{n/2} + 3 \approx \tfrac{3}{2}n$ ($n+3$ up to a permutation of the qubits), improving on the previous best of $2n-2$.
     \item We show numerically that, on random instances, the depth of our constructions is close to $5n$ and $n+3$ respectively, so that the up-to-permutation bounds are essentially attained in practice, even without permuting the qubits.
 \end{itemize}

Both constructions are constructive and run in classical polynomial time. The technical core of the paper is a collection of circuit rewritings of \{CNOT$+$CZ\} circuits. Our guiding observation is that the depth of a Clifford circuit is not governed by the CNOT layers alone: what matters is how well the CZ layers can be \emph{absorbed} into the surrounding CNOT structure.
Revisiting Kutin et al.'s construction through the Bruhat decomposition of linear reversible operators \cite{goubault2026designs}, we prove a new decomposition of any CNOT circuit into three brickwork sublayers, two of which are built entirely from SWAP-type gates. Although this decomposition has depth $6n$ rather than the best known upper bound $5n$, its rigid structure lets us absorb every adjacent CZ layer at the sole cost of single-qubit $S$ insertions, generalizing the CZ-absorption result of Maslov and Yang \cite{maslov2023cnot}. 
The same rewriting philosophy, specialized to graph states, yields our stabilizer-state construction.

The paper is organized as follows. \cref{sec::background} fixes notation and recalls the background on Clifford normal forms, two-qubit gate depth under LNN connectivity, and Kutin et al.'s construction. \cref{sec::clifford} presents our depth-$6n$ construction for arbitrary Clifford operators and \cref{sec::stabilizer} presents our construction for stabilizer state preparation. We conclude in \cref{sec::conclusion}.

\section{Background} \label{sec::background}

\paragraph{Clifford operators.}
The $n$-qubit Pauli group $\mathcal{P}_n$ is generated by the single-qubit Pauli matrices $I$, $X$, $Y$, $Z$ acting on $n$ qubits, together with the global phases $\{\pm 1, \pm i\}$. A Clifford operator is a unitary $U$ that maps
the Pauli group to itself under conjugation, that is, 
\[ U P U^{\dagger} \in \mathcal{P}_n \text{ for every } P \in \mathcal{P}_n. \]
Up to a global phase, the Clifford operators form a finite group, and every one of them can be written as a circuit over
the gate set $\{\H, \S, \CNOT\}$, where H is the Hadamard gate and S the phase gate.

A Clifford operator is completely determined by how it transforms the $2n$ Pauli generators $X_1, \dots, X_n, Z_1, \dots, Z_n$.
Using a symplectic encoding for the Pauli matrices, any Clifford operator admits a compact classical description as a $2n \times 2n$ binary matrix over $\mathbb{F}_2$, a tableau that stores the image of each Pauli $Z_i$ or $X_i$,
together with a sign for each generator \cite{gottesman1997stabilizer}. This is what allows Clifford circuits to be manipulated and
simulated efficiently on a classical computer \cite{aaronson2004improved}, and the tableau is the object on which our synthesis
algorithms ultimately operate. 

\begin{figure}
\center
\widegraphic[scale=1]{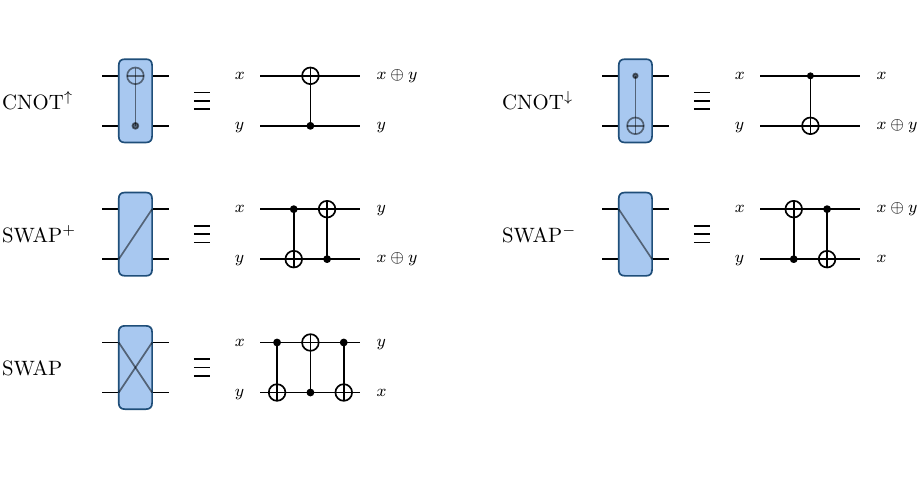}
\caption{Summary of the CNOT-boxes that will be used in this paper.}
\label{fig::linear_reversible_operators}
\end{figure}

\begin{figure}
\center
\widegraphic[scale=0.75]{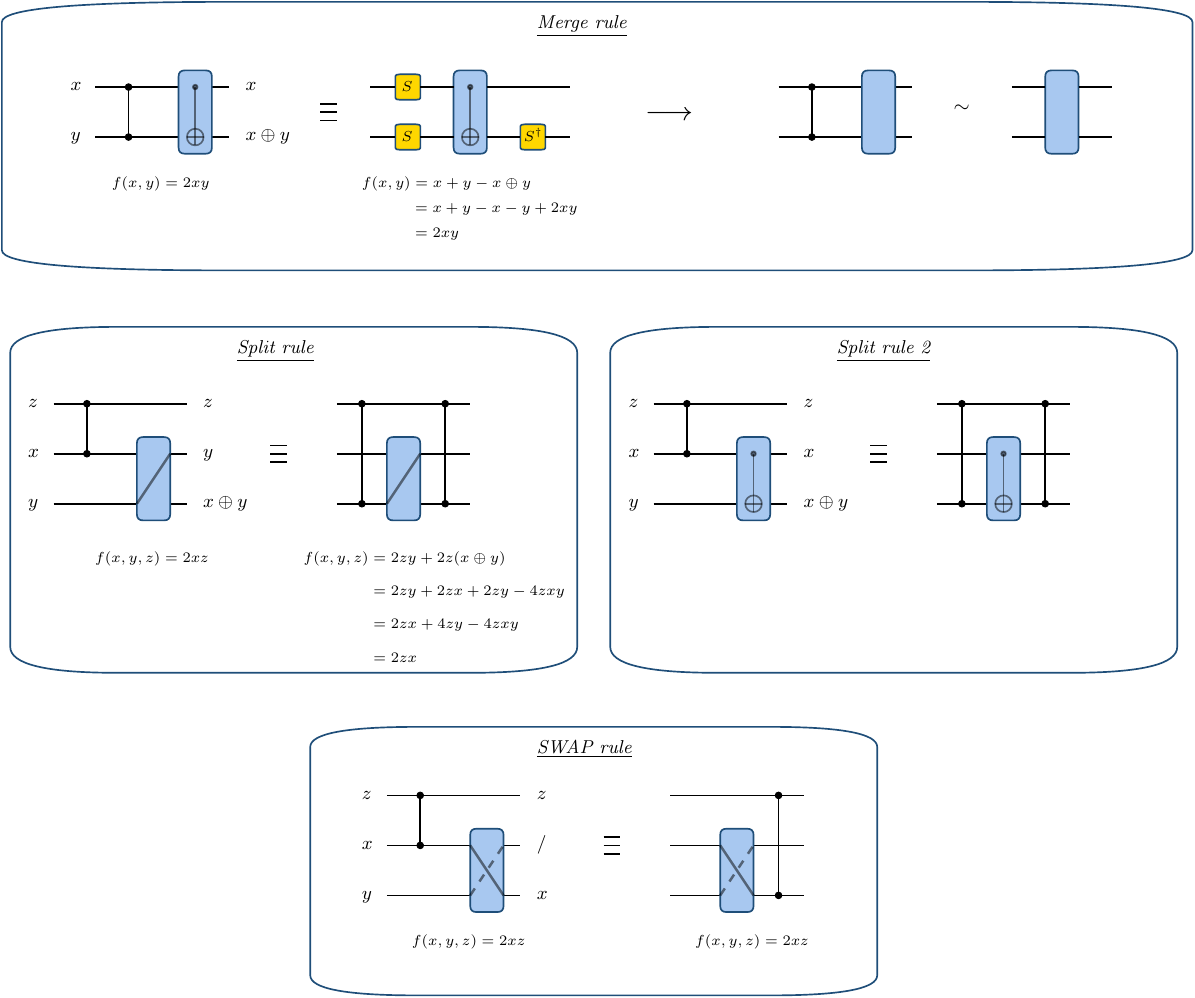}
\caption{Summary of the basic rewriting rules that will be used in this paper. The CNOT structure is unchanged, so we just have to check
that the phase $e^{i\frac{\pi}{2} f(x,y)}$ applied is the same. The merge rule is true up to S insertions and valid for any box that is not the identity gate.}
\label{fig::rewriting_rules}
\end{figure}

\paragraph{Gates and rewriting rules.}
The technical core of this paper is the rewriting of \{CNOT+CZ\} circuits as \{CNOT+S\} circuits.
It will often be useful to reason in terms of box-based circuits where a box belongs to a 
subset of CNOT circuits on two qubits. There are only five nontrivial operators, which are summarized in \cref{fig::linear_reversible_operators} with 
their name, circuit notation, and functionality. Besides, most of our proofs are graphical and rely on rewriting rules involving CZ gates and CNOT circuits. 
All rules that will be used are given in \cref{fig::rewriting_rules}. They define an equivalence relationship $\sim$ when two circuits are equal up to 
$S$ insertions.

\paragraph{Normal form for Clifford circuits.} The implementation of Clifford operators is well understood with the use of normal forms, 
i.e., a fixed sequence of layers where each layer is either a specific subcircuit with particular gates in it, or a specific kind of operator. 
For instance, the first normal form proposed by Aaronson and Gottesman in \cite{aaronson2004improved} is
\[ \Hlay + \CNOTlay  + \Slay + \CNOTlay + \Slay + \CNOTlay + \Hlay + \Slay + \CNOTlay + \Slay + \CNOTlay \]
where $\Hlay$ stands for a layer of Hadamard gates, $\Slay$ a layer of phase gates and $\CNOTlay$ is a layer of CNOT gates. 

Several normal forms were proposed since, looking at more efficient implementations (e.g., with fewer layers). We propose a summary in \cref{tab:clifford-normal-forms}. 
In this paper, we will improve on the normal form given in \cite{DBLP:journals/quantum/DuncanKPW20} 
\[ \Slay + \CZlay + \CNOTlay + \Hlay + \CZlay + \Slay + \Hlay. \]

\paragraph{Two-qubit gate depth.} The longer the calculation, the more the system is prone to errors. 
A natural way to evaluate the duration of a computation is to use the depth of the quantum circuit to implement. 
For Clifford circuits, there can only be a constant number of 1-qubit gates between two 2-qubit gates, such that the computational time can be approximated by the depth of the 2-qubit gates only. 
As most of the recent implementations of Clifford circuits rely on the CNOT gate, 
we will equivalently use the CNOT-depth as a metric. This covers a wide range of hardware that have access to the CNOT gate up to 1-qubit gates.
Given a normal form, the depth is given by the sum of the depth of each 2-qubit layer.

\paragraph{LNN connectivity.} For many quantum hardware, the interactions between the qubits are local. Two-qubit gates cannot be applied to any pair of qubits 
but only to a specific subset of pairs which are usually given by the graph connectivity of the hardware. Common examples include the grid. In this paper, we 
will focus on the line connectivity, also called LNN (Linear Nearest Neighbor) connectivity. To respect connectivity constraints, one can start from a circuit designed
with an all-to-all connectivity and use SWAP insertion techniques to move the qubits until the two-qubit gates are applied on neighboring qubits in the hardware \cite{DBLP:conf/asplos/LiDX19,zou2024lightsabre}. 
For specific synthesis problems however, like Clifford synthesis, direct methods are usually much more efficient \cite{DBLP:journals/qic/KissingerG20}. 

\paragraph{Two-qubit gate depth in LNN connectivity.}

To evaluate the depth under LNN connectivity we need to evaluate the depth of CNOT and CZ layers. We rely on two results: 
\begin{itemize}
    \item any CNOT layer can be implemented in depth at most $5n$ using the construction from Kutin et al. \cite{DBLP:journals/cjtcs/KutinMS07},
    \item any CZ layer can be implemented, up to a reversal of the qubits, in depth $2n+2$ using the construction from Maslov and Roetteler \cite{DBLP:journals/tit/MaslovR18} with the {CNOT+S} gate set. 
    The qubit reversal and 4 additional layers of CNOT gates can be absorbed in the CNOT layer and do not impact the validity of the normal forms. Thus, each CZ layer contributes at most $2n-2$ to the overall CNOT-depth.
    Note that this is one example where the CZ layer does not directly refer to a layer of CZ gates, but rather a CNOT+S circuit which is functionally equivalent to a CZ circuit (still up to the qubit reversal).
\end{itemize}

The depths of the different normal forms of the literature are given in 
\cref{tab:clifford-normal-forms}.

\begin{table}[p]
\centering
\captionsetup{font=small, labelfont=bf}
\caption{Layered normal forms for $n$-qubit Clifford circuits. For layers containing two-qubit gates, the index gives the depth of the layer. For CZ layers, the quoted depth $2n-2$ accounts for dropping the four boundary CNOT layers that carry no $\S$ gates (and $2n-4$ in \cite{maslov2023cnot} via an additional optimization).
}
\label{tab:clifford-normal-forms}

\renewcommand{\arraystretch}{1.7}
\setlength{\tabcolsep}{6pt}

\hspace*{-3cm}
\begin{tabular}{@{}c c c c@{}}
\toprule
\textbf{Authors} & \textbf{Year} &
\textbf{Normal form} &
\textbf{Depth (LNN)} \\
\midrule
\\
Aaronson \& Gottesman \cite{aaronson2004improved} &
2004 & \ribbon{\Hl\CNOTl[5n]\Sl\CNOTl[5n]\Sl\CNOTl[5n]\Hl\Sl\CNOTl[5n]\Sl\CNOTl[5n]} & 
$25n$ \\
& \\
\hline
& \\
Maslov \& Roetteler \cite{DBLP:journals/tit/MaslovR18} &
2018 &
\ribbon{\CNOTl[5n]\CZl[2n-2]\Sl\Hl\Sl\CZl[2n-2]\CNOTl[5n]} &
$14n-4$ \\
& \\
\hline
& \\
Duncan et al. \cite{DBLP:journals/quantum/DuncanKPW20} &
2020 &
\ribbon{\Hl\Sl\CZl[2n-2]\CNOTl[5n]\Hl\CZl[2n-2]\Sl\Hl} &
$9n-4$ \\

Bravyi \& Maslov \cite{DBLP:journals/tit/BravyiM21} &
2021 &
\ribbon{\Sl\CNOTl[5n]\CZl[2n-2]\Hl\CZl[2n+2]\Hl\Sl} &
$9n$ \\
& \\
\hline
& \\
Maslov \& Yang \cite{maslov2023cnot} &
2022 &
\ribbon{\PPl[5n]\Hl\CZl[2n-4]\Hl\Sl} &
$7n-4$ \\

Goubault de Brugière et al. \cite{DBLP:journals/quantum/BrugiereMV25} &
2022 &
\ribbon{\PPl[5n]\Hl\CZl[2n-2]\Sl\Hl} &
$7n-2$ \\
& \\
\hline
& \\
\textbf{This work}  &
2026 &
\ribbon{\PPl[3n]\Hl\PPl[2n]\CNOTl[n]\Hl} &
$6n$ \\
\\
\bottomrule
\end{tabular}

\vspace{0.5cm}
{\footnotesize
\hspace*{1.32cm} \Hl\ = layer of single-qubit Hadamards\\
\hspace*{1.87cm} \Sl\ = layer of single-qubit phase ($S$) gates \\
\hspace*{-2.15cm} \textbf{Legend.}\; \CNOTl\ = layer of CNOTs \\
\hspace*{1.4cm} \CZl\ = layer of CZs with qubit reversal. \\
\hspace*{-0.4cm} \PPl\ = layer of CNOT+S. \\
}

\end{table}

\paragraph{Kutin et al.'s construction.}  Any Clifford synthesis algorithm needs to implement a CNOT circuit at some point. 
When restricted to an LNN connectivity, the state-of-the-art method is the construction from Kutin et al \cite{DBLP:journals/cjtcs/KutinMS07} which generates 
circuits of depth at most $5n$. It is a two-step approach: 
\begin{itemize}
  \item first, a triangularization part where the linear reversible operator $A$ is made north-west triangular (i.e, with $A[i,j] = 0$ for $i+j \geq n$).
  \item then, they reduce the north-west triangular operator to the identity. 
\end{itemize}

Both steps rely on a meta-circuit that is a box-based brickwork circuit, consisting of alternating layers of odd/even interactions. 

\bigskip

In Kutin et al.'s construction, the two steps require a brickwork circuit of depth $n$ each.
During step 1, each box can be the identity, a CNOT gate or a SWAP$^+$ gate, with a maximum of 2 CNOT gates per box. This guarantees that step 1 can
be executed in depth at most $2n$. 
During step 2, each box can be a SWAP$^-$ gate or a SWAP gate, with a maximum of 3 CNOT gates per box. This guarantees that step 2 can
be executed in depth at least $2n$ and at most $3n$. Therefore the total depth is at most $5n$. An example with a specific operator on $6$ qubits
is given in \cref{fig::kutin}.

\bigskip

For the purpose of this paper, we do not need to go into more details. We invite the reader to read Section 7 of \cite{DBLP:journals/cjtcs/KutinMS07}.  
We will revisit step 1 of Kutin et al.'s construction in a self-contained manner.

\clearpage
\section{Clifford operator in depth $6n$} \label{sec::clifford}

Our construction improves on the normal form 
\[ \Slay+\CZlay+\Hfull+\CNOTlay+\CZlay+\Slay+\Hlay \]

mentioned in \cref{sec::background}. The {\Hfull} layer in bold indicates that the layer is always ``full", i.e, a Hadamard gate is always applied on each qubit. 
Our approach relies on two novel results. First we give a new decomposition for CNOT circuits that exhibits skeleton CNOT circuits of interest. $::$ denotes left-to-right circuit concatenation (so that $C_1 :: C_2$ corresponds to the matrix product $C_2 \cdot C_1$).

\begin{theorem}
    Any n-qubit {\normalfont CNOT} circuit $B$ can be decomposed as 
     \[ B = \Aone :: \Atwo :: \Athree \]
where: 
\begin{itemize}
    \item $\Aone$ is a \{{\normalfont SWAP}$^-$, {\normalfont SWAP}\}-based brickwork circuit of depth $n$,
    \item $\Atwo$ is a \{{\normalfont SWAP}$^+$, {\normalfont SWAP}$^-$\}-based brickwork circuit of depth $n$,
    \item $\Athree$ is a \{{\normalfont CNOT}\}-based circuit of depth at most $n$.
\end{itemize}  
    \label{thm::decomp}
\end{theorem}

The construction from Kutin et al. \cite{DBLP:journals/cjtcs/KutinMS07} proposes a decomposition of the form $B = \Aone :: \Atwo$ where $\Aone$ and $\Atwo$ have similar structure. 
The main difference in our construction is that we enforce $\Atwo$ to be a \{{\normalfont SWAP}$^+$, {\normalfont SWAP}$^-$\}-based brickwork circuit while Kutin et al.'s construction is a \{SWAP$^+$, CNOT, I$_2$\}-based one.
This is achieved at the cost of a residual circuit $\Athree$.

\bigskip

\begin{figure}
\begin{subfigure}[t]{1\linewidth}
\widegraphic[scale=0.5]{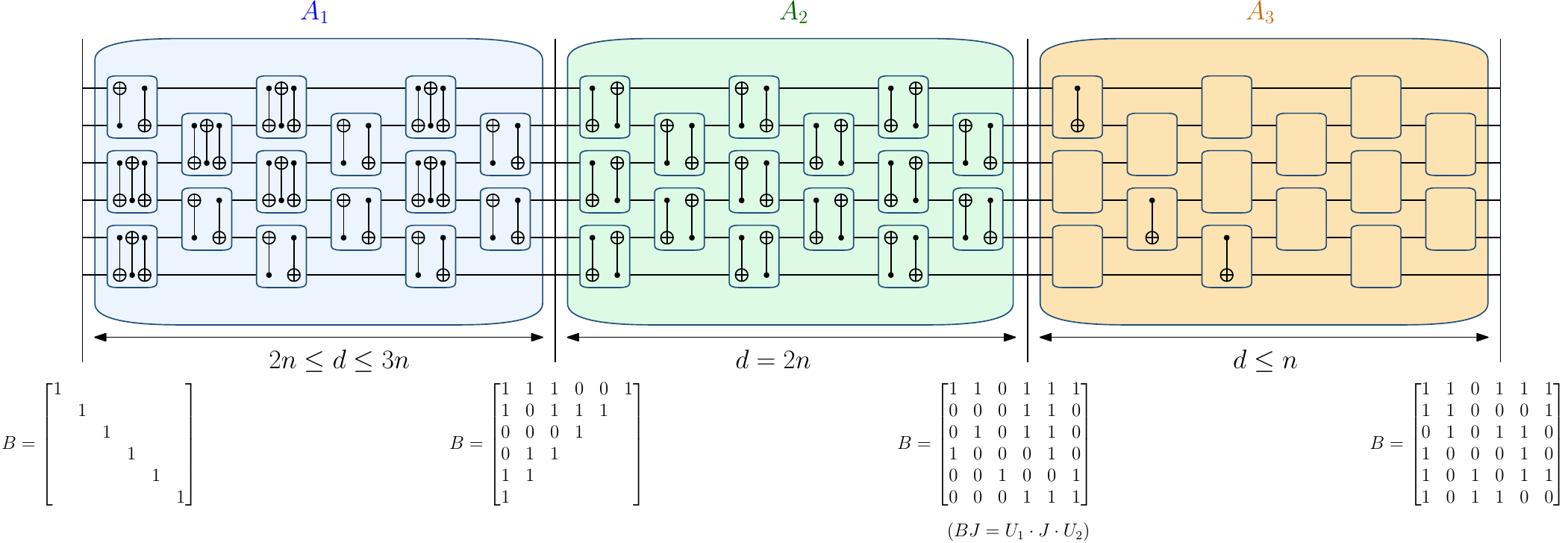}
\caption{Using \cref{thm::decomp}.}
\end{subfigure}

\bigskip

\bigskip

\begin{subfigure}[t]{1\linewidth}
\widegraphic[scale=0.5]{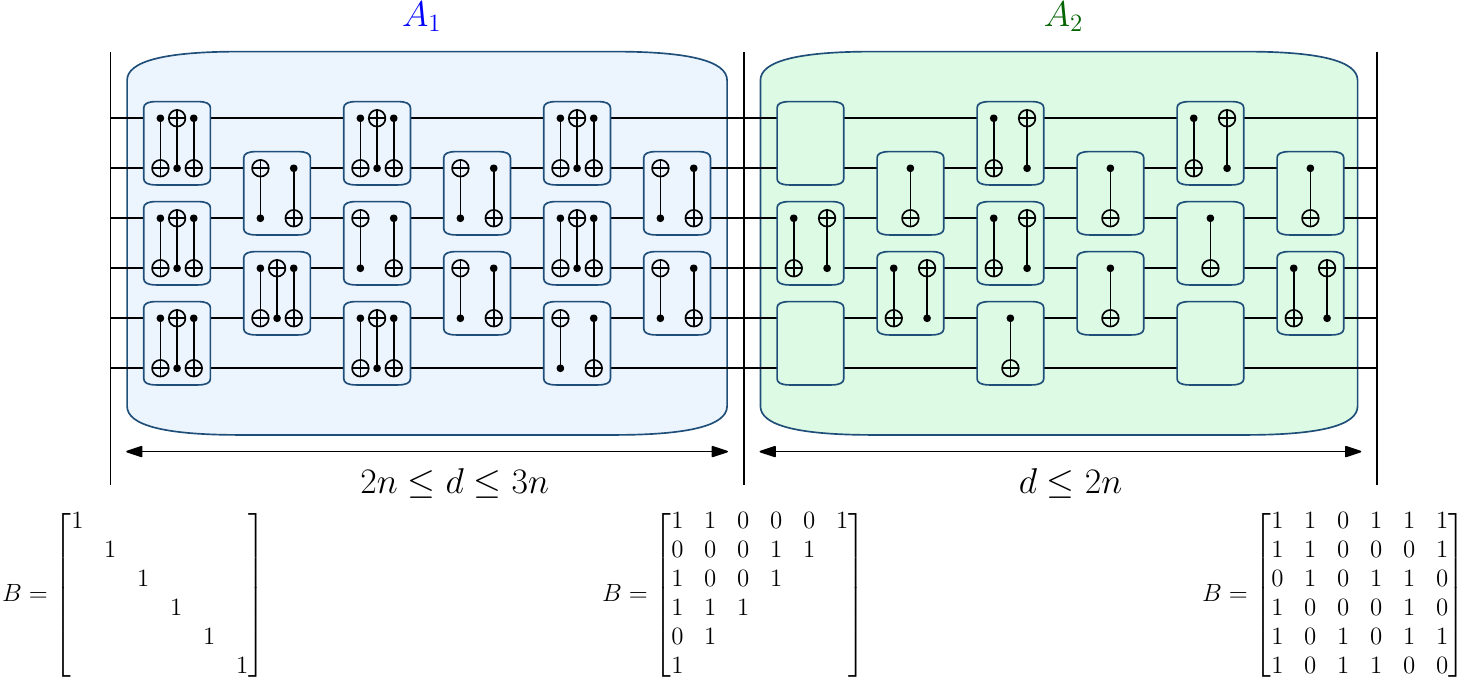}
\caption{Using Kutin et al.'s decomposition \cite{DBLP:journals/cjtcs/KutinMS07}.}
\label{fig::kutin}
\end{subfigure}

\bigskip

\bigskip

\caption{Decomposition of the operator
$B =\,$\scalebox{0.5}{$\begin{bmatrix} 
1 & 1 & 0 & 1 & 1 & 1 \\
1 & 1 & 0 & 0 & 0 & 1 \\
0 & 1 & 0 & 1 & 1 & 0 \\
1 & 0 & 0 & 0 & 1 & 0 \\
1 & 0 & 1 & 0 & 1 & 1 \\
1 & 0 & 1 & 1 & 0 & 0 
 \end{bmatrix}$}. The first step implements north-west triangular operators. The second step (read backwards) reduces arbitrary operators to north-west triangular ones.
 Note that the two $\Aone$'s do not implement the same north-west triangular operator. The main difference between the two constructions is the residual circuit $\Athree$ that ensures that the circuit 
 for $\Atwo$ contains $\text{SWAP}^+$ or $\text{SWAP}^-$ gates in each box. Our construction provides worse total depth (at most $6n$ versus $5n$ for Kutin et al.) but the new property for $\Atwo$
 will result in a depth reduction in the Clifford case.}
\label{fig::cnot_decomp}
\end{figure}

$\Aone$ is a \{SWAP$^-$, SWAP\}-based brickwork circuit of depth $n$. The SWAP gate requires 3 CNOTs to be implemented and is the costliest gate. 
Therefore, as a CNOT-based circuit $\Aone$ is of CNOT-depth at most $3n$. With similar arguments $\Atwo$ is of CNOT-depth $2n$ exactly and $\Athree$ is of CNOT-depth at most $n$. 
Overall, our construction implements CNOT operators in CNOT-depth at most $6n$, which is worse than Kutin et al.'s construction 
but with a better structure that provides a depth reduction for the Clifford case. 
We illustrate the decomposition of \cref{thm::decomp} with an example on 6 qubits on a random operator in \cref{fig::cnot_decomp}.
%%%%%%%%%%%%%%%%%%%%%
% IBM Colors
%
% green 0.867188, 0.980469, 0.898438
% blue 0.925781, 0.957031, 0.996094
% magenta 0.996094, 0.9375, 0.964844
% red 0.996094, 0.839844, 0.847656
% pink (?) 0.976 0.851 0.976
%

\begin{figure}
\widegraphic[scale=0.35]{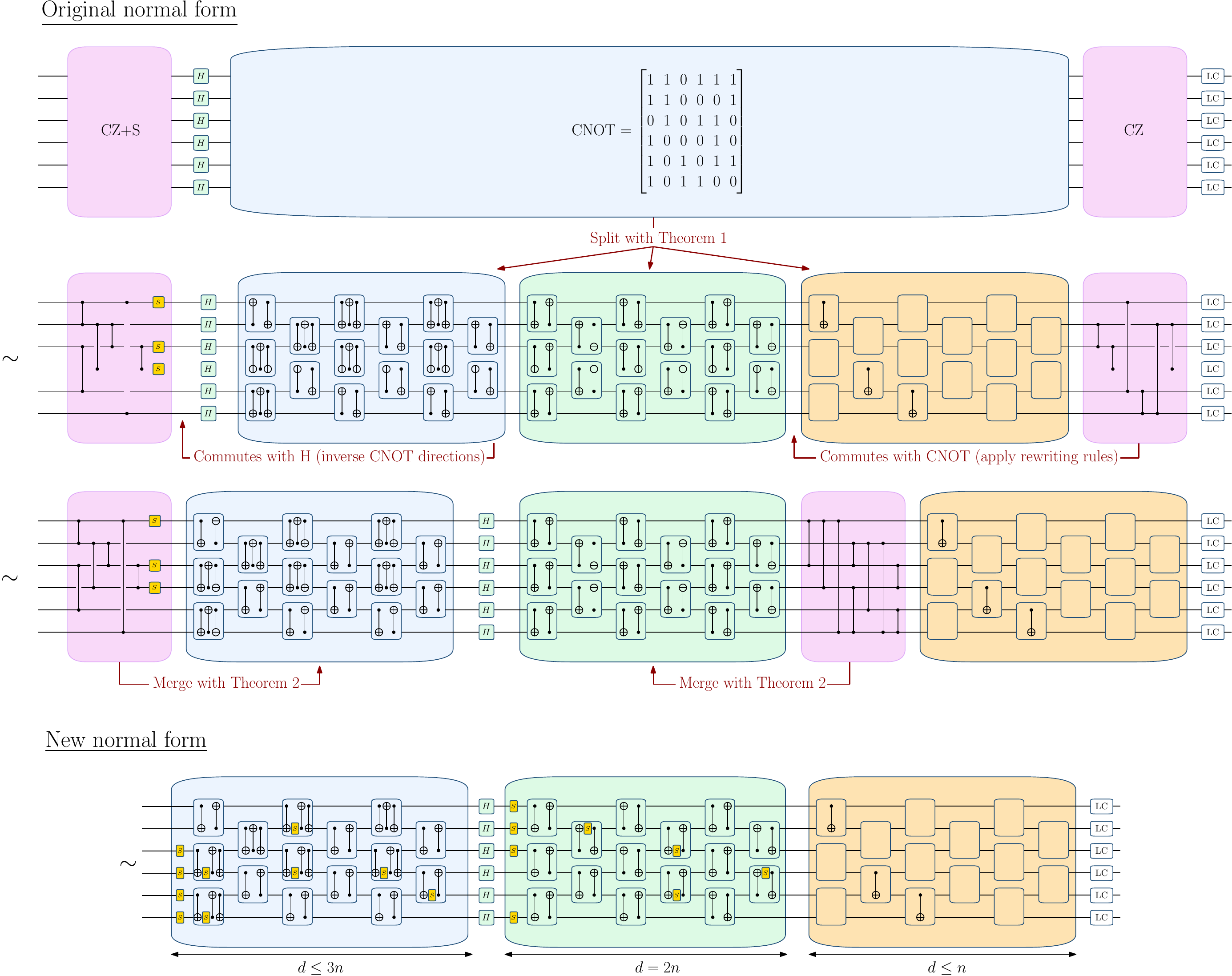}
\bigskip
\caption{Overview of the rewriting process of Clifford circuits. We start from the normal form in \cite{DBLP:journals/quantum/DuncanKPW20}. We use \cref{thm::decomp} to rewrite the CNOT part as 
three blocks. Two blocks are \{SWAP, SWAP$^+$, SWAP$^-$\}-based. After a series of commutations, we apply \cref{thm::merge} to merge the CZ parts with the CNOT circuits by inserting S gates. 
Even though \cref{thm::decomp} provides a CNOT decomposition worse than the state-of-the-art, all CZ parts are absorbed. This results in a total CNOT-depth at most $6n$.}
\label{fig::flow_clifford}
\end{figure}

\bigskip

In \cite{maslov2023cnot} it was shown how to merge any adjacent CZ circuit with a \{SWAP, SWAP$^+$\}-based brickwork circuit of depth $n$. 
Our second result generalizes the CZ absorption to arbitrary depth-$n$ brickwork circuits made of SWAP, SWAP$^+$ and SWAP$^-$ gates. 
\bigskip

\begin{theorem}
    Given any n-qubit \{{\normalfont SWAP}, {\normalfont SWAP$^+$}, {\normalfont SWAP$^-$}\}-based brickwork circuit of depth $n$, any adjacent {\normalfont CZ} circuit can be absorbed with suitable insertion of $S$ gates.
    \label{thm::merge}
\end{theorem}

\clearpage
\cref{thm::decomp} gives a new normal form 
\[ \Slay + \CZlay + \Hfull + \CNOTlay[3n] + \CNOTlay[2n] + \CNOTlay[n] + \CZlay + \Slay + \Hlay \] 
where the indices highlight the maximum depth of each $\CNOTlay$ layer. 
We commute trivially the $\CNOTlay[3n]$ layer with the full layer $\Hfull$ by flipping the directions of the CNOT gates. 
We also commute the right $\CZlay + \Slay$ layer with the $\CNOTlay[n]$ layer. We end up with the form 
\[
  \colorbox{Pcol!30}{$\Slay + \CZlay + \CNOTlay[3n]$}
  + \Hfull
  + \colorbox{Pcol!30}{$\CNOTlay[2n] + \CZlay + \Slay$}
  + \CNOTlay[n] + \Hlay
\]
\cref{thm::merge} ensures that both $\CZlay + \Slay$ layers can be merged to give a normal form 
\[ \PPlay[3n] + \Hfull + \PPlay[2n] + \CNOTlay[n] + \Hlay \]

where $\PPlay$ is now a Clifford phase polynomial layer, i.e., a CNOT+S circuit consisting of the initial $\CNOTlay$ layer with additional S gates.
Note that the CNOT depth of the $\PPlay$ layers is unchanged by inserting S gates and equals the depth of the initial $\CNOTlay$ layers. 
Summing the depths of each layer gives our main result: 

 \begin{theorem}
     Any n-qubit Clifford operator can be implemented in CNOT-depth at most $6n$ on an LNN architecture. 
     \label{thm::main_result_operator}
 \end{theorem}

An overall flow of the construction with its key novelties is shown in \cref{fig::flow_clifford}, based on the example of \cref{fig::cnot_decomp}. 
The rest of the section is dedicated to the proofs of our two theorems.

\subsection{Proof of \cref{thm::decomp}}

$\Aone$ is given by step 2 of Kutin et al.'s construction. 
To compute $\Atwo$ and $\Athree$ we revisit the proof of step 1 from Kutin et al.'s construction \cite{DBLP:journals/cjtcs/KutinMS07} by using the Bruhat decomposition on the set of linear reversible operators. 
This part is heavily influenced by a previous work of one of the authors who applied the Bruhat decomposition on unitary matrices for chip designs in linear optics \cite{goubault2026designs}.

\begin{theorem}[Bruhat decomposition] 
\label{thm::bruhat}
Let $A \in GL_n(\mathbb{F}_2)$, there exist two upper triangular matrices $U_1, U_2$ and a unique permutation matrix $P$ such that
\[ A = U_1 \cdot P \cdot U_2. \]
\end{theorem}
\smallskip
The triangularization step of Kutin et al's construction is equivalent to reducing $P$ to the identity. 
When restricted to an LNN connectivity, all the available operations have an easy-to-track action on $P$ such that we can design a synthesis algorithm.

\begingroup
\begin{table}[h]
\centering
\captionsetup{font=small, labelfont=bf}
\caption{Local rewriting rules for the decomposition $A = U_1\, P\, U_2$
acting on rows $i, i+1$.
$p_i$ (resp.\ $p_{i+1}$) denotes the column of the unique nonzero entry
of row $i$ (resp.\ $i+1$) of $P$.
Each case occupies two sub-rows.
The \emph{first update} phase lists up to two column operations on $U_1$
(chosen to restore upper-triangularity) along with the row operations they
induce on $P$, connected by $\Rightarrow$.
The \emph{second update} then absorbs the remaining off-diagonal of $P$
via a single column operation on $P$, which propagates as a row operation
on $U_2$ --- always chosen so that $U_2$ stays upper-triangular.}
\label{tab:rewriting-rules}

\renewcommand{\arraystretch}{1.4}
\setlength{\tabcolsep}{7pt}
\setlength{\aboverulesep}{0pt}
\setlength{\belowrulesep}{0pt}
\footnotesize

\hspace*{-2cm}
\resizebox{17cm}{!}{%
\begin{tabular}{@{}c c c c c c l c c l c@{}}
\toprule
\multirow{2}{*}{$\Uidx$} &
\multirow{2}{*}{\textbf{Op on $A$}} &
\multirow{2}{*}{\makecell{$\Uidx$ \\ \textbf{after Op}}} &
\multirow{2}{*}{\textbf{\#}} &
\multirow{2}{*}{\textbf{label}} &
\multicolumn{2}{c}{\textbf{First update}} &
\multirow{2}{*}{\makecell{$\Pidx$ \\ \textbf{after row op}}} &
\multicolumn{2}{c}{\textbf{Second update}} &
\multirow{2}{*}{\textbf{labels}} \\
\cmidrule(lr){6-7} \cmidrule(lr){9-10}
 & & & & & col op on $U_1$ & induced row op on $P$ & & col op on $P$ & induced row op on $U_2$ & \\
\midrule

% ====================== U_1 = I  ===================================
% Case 1
\rowcolor{tintA}
\cellcolor{tintA} & \cellcolor{tintA} & \cellcolor{tintA} &  &  & $\colSw{i}{i+1}$ & $\indu \rowSw{i}{i+1}$ &  &  &  &  \\
\rowcolor{tintA}
\cellcolor{tintA} & \cellcolor{tintA} & \cellcolor{tintA} & \multirow{-2}{*}{1} & \multirow{-2}{*}{$\labLT$} & $\colAdd{i+1}{i}$ & $\indu \rowAdd{i}{i+1}$ & \multirow{-2}{*}{$\submat{0}{1}{1}{1}$} & \multirow{-2}{*}{$\colAdd{p_i}{p_{i+1}}$} & \multirow{-2}{*}{$\indu \rowAdd{p_{i+1}}{p_i}$} & \multirow{-2}{*}{\lblSwap} \\
\cmidrule(l){4-11}
% Case 2
\rowcolor{tintB}
\cellcolor{tintA} & \cellcolor{tintA} & \cellcolor{tintA} &  &  &  &  &  &  &  &  \\
\cellcolor{tintA} & \cellcolor{tintA}\multirow{-4}{*}{$\opCNii$} & \cellcolor{tintA}\multirow{-4}{*}{$\subTl$} & \cellcolor{tintB}\multirow{-2}{*}{2} & \cellcolor{tintB}\multirow{-2}{*}{$\labGT$} & \cellcolor{tintB}\multirow{-2}{*}{$\colAdd{i+1}{i}$} & \cellcolor{tintB}\multirow{-2}{*}{$\indu \rowAdd{i}{i+1}$} & \cellcolor{tintB}\multirow{-2}{*}{$\subTl$} & \cellcolor{tintB}\multirow{-2}{*}{$\colAdd{p_{i+1}}{p_i}$} & \cellcolor{tintB}\multirow{-2}{*}{$\indu \rowAdd{p_i}{p_{i+1}}$} & \cellcolor{tintB}\multirow{-2}{*}{\lblKeep} \\
\cmidrule(l){2-11}
% Case 3
\rowcolor{tintA}
\cellcolor{tintA} & \cellcolor{tintB} & \cellcolor{tintB} &  &  &  &  &  &  &  &  \\
\rowcolor{tintA}
\cellcolor{tintA} & \cellcolor{tintB} & \cellcolor{tintB} & \multirow{-2}{*}{3} & \multirow{-2}{*}{$\labLT$} & \multirow{-2}{*}{/} & \multirow{-2}{*}{/} & \multirow{-2}{*}{$\subId$} & \multirow{-2}{*}{/} & \multirow{-2}{*}{/} & \multirow{-2}{*}{\lblKeep} \\
\cmidrule(l){4-11}
% Case 4
\rowcolor{tintB}
\cellcolor{tintA} & \cellcolor{tintB} & \cellcolor{tintB} &  &  &  &  &  &  &  &  \\
\rowcolor{tintB}
\cellcolor{tintA} & \cellcolor{tintB}\multirow{-4}{*}{$\opCNji$} & \cellcolor{tintB}\multirow{-4}{*}{$\subT$} & \multirow{-2}{*}{4} & \multirow{-2}{*}{$\labGT$} & \multirow{-2}{*}{/} & \multirow{-2}{*}{/} & \multirow{-2}{*}{$\subId$} & \multirow{-2}{*}{/} & \multirow{-2}{*}{/} & \multirow{-2}{*}{\lblKeep} \\
\cmidrule(l){2-11}
% Case 5
\rowcolor{tintA}
\cellcolor{tintA} & \cellcolor{tintA} & \cellcolor{tintA} &  &  & $\colSw{i}{i+1}$ & $\indu \rowSw{i}{i+1}$ &  &  &  &  \\
\rowcolor{tintA}
\cellcolor{tintA} & \cellcolor{tintA} & \cellcolor{tintA} & \multirow{-2}{*}{5} & \multirow{-2}{*}{$\labLT$} & $\colAdd{i+1}{i}$ & $\indu \rowAdd{i}{i+1}$ & \multirow{-2}{*}{$\submat{0}{1}{1}{1}$} & \multirow{-2}{*}{$\colAdd{p_i}{p_{i+1}}$} & \multirow{-2}{*}{$\indu \rowAdd{p_{i+1}}{p_i}$} & \multirow{-2}{*}{\lblSwap} \\
\cmidrule(l){4-11}
% Case 6
\rowcolor{tintB}
\cellcolor{tintA} & \cellcolor{tintA} & \cellcolor{tintA} &  &  &  &  &  &  &  &  \\
\cellcolor{tintA} & \cellcolor{tintA}\multirow{-4}{*}{$\opSwapP$} & \cellcolor{tintA}\multirow{-4}{*}{$\submat{0}{1}{1}{1}$} & \cellcolor{tintB}\multirow{-2}{*}{6} & \cellcolor{tintB}\multirow{-2}{*}{$\labGT$} & \cellcolor{tintB}\multirow{-2}{*}{$\colAdd{i+1}{i}$} & \cellcolor{tintB}\multirow{-2}{*}{$\indu \rowAdd{i}{i+1}$} & \cellcolor{tintB}\multirow{-2}{*}{$\subTl$} & \cellcolor{tintB}\multirow{-2}{*}{$\colAdd{p_{i+1}}{p_i}$} & \cellcolor{tintB}\multirow{-2}{*}{$\indu \rowAdd{p_i}{p_{i+1}}$} & \cellcolor{tintB}\multirow{-2}{*}{\lblKeep} \\
\cmidrule(l){2-11}
% Case 7
\rowcolor{tintA}
\cellcolor{tintA} & \cellcolor{tintB} & \cellcolor{tintB} &  &  &  &  &  &  &  &  \\
\rowcolor{tintA}
\cellcolor{tintA} & \cellcolor{tintB} & \cellcolor{tintB} & \multirow{-2}{*}{7} & \multirow{-2}{*}{$\labLT$} & \multirow{-2}{*}{$\colSw{i}{i+1}$} & \multirow{-2}{*}{$\indu \rowSw{i}{i+1}$} & \multirow{-2}{*}{$\subSw$} & \multirow{-2}{*}{/} & \multirow{-2}{*}{/} & \multirow{-2}{*}{\lblSwap} \\
\cmidrule(l){4-11}
% Case 8
\rowcolor{tintB}
\cellcolor{tintA} & \cellcolor{tintB} & \cellcolor{tintB} &  &  &  &  &  &  &  &  \\
\cellcolor{tintA}\multirow{-16}{*}{$\subId$} & \cellcolor{tintB}\multirow{-4}{*}{$\opSwapM$} & \cellcolor{tintB}\multirow{-4}{*}{$\submat{1}{1}{1}{0}$} & \cellcolor{tintB}\multirow{-2}{*}{8} & \cellcolor{tintB}\multirow{-2}{*}{$\labGT$} & \cellcolor{tintB}\multirow{-2}{*}{$\colSw{i}{i+1}$} & \cellcolor{tintB}\multirow{-2}{*}{$\indu \rowSw{i}{i+1}$} & \cellcolor{tintB}\multirow{-2}{*}{$\subSw$} & \cellcolor{tintB}\multirow{-2}{*}{/} & \cellcolor{tintB}\multirow{-2}{*}{/} & \cellcolor{tintB}\multirow{-2}{*}{\lblSwap} \\
\midrule

% ====================== U_1 = T  ===================================
% Case 9
\rowcolor{tintA}
\cellcolor{tintB} & \cellcolor{tintA} & \cellcolor{tintA} &  &  &  &  &  &  &  &  \\
\rowcolor{tintA}
\cellcolor{tintB} & \cellcolor{tintA} & \cellcolor{tintA} & \multirow{-2}{*}{9} & \multirow{-2}{*}{$\labLT$} & \multirow{-2}{*}{$\colSw{i}{i+1}$} & \multirow{-2}{*}{$\indu \rowSw{i}{i+1}$} & \multirow{-2}{*}{$\subSw$} & \multirow{-2}{*}{/} & \multirow{-2}{*}{/} & \multirow{-2}{*}{\lblSwap} \\
\cmidrule(l){4-11}
% Case 10
\rowcolor{tintB}
\cellcolor{tintB} & \cellcolor{tintA} & \cellcolor{tintA} &  &  &  &  &  &  &  &  \\
\cellcolor{tintB} & \cellcolor{tintA}\multirow{-4}{*}{$\opCNii$} & \cellcolor{tintA}\multirow{-4}{*}{$\submat{1}{1}{1}{0}$} & \cellcolor{tintB}\multirow{-2}{*}{10} & \cellcolor{tintB}\multirow{-2}{*}{$\labGT$} & \cellcolor{tintB}\multirow{-2}{*}{$\colSw{i}{i+1}$} & \cellcolor{tintB}\multirow{-2}{*}{$\indu \rowSw{i}{i+1}$} & \cellcolor{tintB}\multirow{-2}{*}{$\subSw$} & \cellcolor{tintB}\multirow{-2}{*}{/} & \cellcolor{tintB}\multirow{-2}{*}{/} & \cellcolor{tintB}\multirow{-2}{*}{\lblSwap} \\
\cmidrule(l){2-11}
% Case 11
\rowcolor{tintA}
\cellcolor{tintB} & \cellcolor{tintB} & \cellcolor{tintB} &  &  &  &  &  &  &  &  \\
\rowcolor{tintA}
\cellcolor{tintB} & \cellcolor{tintB} & \cellcolor{tintB} & \multirow{-2}{*}{11} & \multirow{-2}{*}{$\labLT$} & \multirow{-2}{*}{/} & \multirow{-2}{*}{/} & \multirow{-2}{*}{$\subId$} & \multirow{-2}{*}{/} & \multirow{-2}{*}{/} & \multirow{-2}{*}{\lblKeep} \\
\cmidrule(l){4-11}
% Case 12
\rowcolor{tintB}
\cellcolor{tintB} & \cellcolor{tintB} & \cellcolor{tintB} &  &  &  &  &  &  &  &  \\
\rowcolor{tintB}
\cellcolor{tintB} & \cellcolor{tintB}\multirow{-4}{*}{$\opCNji$} & \cellcolor{tintB}\multirow{-4}{*}{$\subId$} & \multirow{-2}{*}{12} & \multirow{-2}{*}{$\labGT$} & \multirow{-2}{*}{/} & \multirow{-2}{*}{/} & \multirow{-2}{*}{$\subId$} & \multirow{-2}{*}{/} & \multirow{-2}{*}{/} & \multirow{-2}{*}{\lblKeep} \\
\cmidrule(l){2-11}
% Case 13
\rowcolor{tintA}
\cellcolor{tintB} & \cellcolor{tintA} & \cellcolor{tintA} &  &  &  &  &  &  &  &  \\
\rowcolor{tintA}
\cellcolor{tintB} & \cellcolor{tintA} & \cellcolor{tintA} & \multirow{-2}{*}{13} & \multirow{-2}{*}{$\labLT$} & \multirow{-2}{*}{$\colSw{i}{i+1}$} & \multirow{-2}{*}{$\indu \rowSw{i}{i+1}$} & \multirow{-2}{*}{$\subSw$} & \multirow{-2}{*}{/} & \multirow{-2}{*}{/} & \multirow{-2}{*}{\lblSwap} \\
\cmidrule(l){4-11}
% Case 14
\rowcolor{tintB}
\cellcolor{tintB} & \cellcolor{tintA} & \cellcolor{tintA} &  &  &  &  &  &  &  &  \\
\cellcolor{tintB} & \cellcolor{tintA}\multirow{-4}{*}{$\opSwapP$} & \cellcolor{tintA}\multirow{-4}{*}{$\subSw$} & \cellcolor{tintB}\multirow{-2}{*}{14} & \cellcolor{tintB}\multirow{-2}{*}{$\labGT$} & \cellcolor{tintB}\multirow{-2}{*}{$\colSw{i}{i+1}$} & \cellcolor{tintB}\multirow{-2}{*}{$\indu \rowSw{i}{i+1}$} & \cellcolor{tintB}\multirow{-2}{*}{$\subSw$} & \cellcolor{tintB}\multirow{-2}{*}{/} & \cellcolor{tintB}\multirow{-2}{*}{/} & \cellcolor{tintB}\multirow{-2}{*}{\lblSwap} \\
\cmidrule(l){2-11}
% Case 15
\rowcolor{tintA}
\cellcolor{tintB} & \cellcolor{tintB} & \cellcolor{tintB} &  &  & $\colSw{i}{i+1}$ & $\indu \rowSw{i}{i+1}$ &  &  &  &  \\
\rowcolor{tintA}
\cellcolor{tintB} & \cellcolor{tintB} & \cellcolor{tintB} & \multirow{-2}{*}{15} & \multirow{-2}{*}{$\labLT$} & $\colAdd{i+1}{i}$ & $\indu \rowAdd{i}{i+1}$ & \multirow{-2}{*}{$\submat{0}{1}{1}{1}$} & \multirow{-2}{*}{$\colAdd{p_i}{p_{i+1}}$} & \multirow{-2}{*}{$\indu \rowAdd{p_{i+1}}{p_i}$} & \multirow{-2}{*}{\lblSwap} \\
\cmidrule(l){4-11}
% Case 16
\rowcolor{tintB}
\cellcolor{tintB} & \cellcolor{tintB} & \cellcolor{tintB} &  &  &  &  &  &  &  &  \\
\rowcolor{tintB}
\cellcolor{tintB}\multirow{-16}{*}{$\subT$} & \cellcolor{tintB}\multirow{-4}{*}{$\opSwapM$} & \cellcolor{tintB}\multirow{-4}{*}{$\subTl$} & \multirow{-2}{*}{16} & \multirow{-2}{*}{$\labGT$} & \multirow{-2}{*}{$\colAdd{i+1}{i}$} & \multirow{-2}{*}{$\indu \rowAdd{i}{i+1}$} & \multirow{-2}{*}{$\subTl$} & \multirow{-2}{*}{$\colAdd{p_{i+1}}{p_i}$} & \multirow{-2}{*}{$\indu \rowAdd{p_i}{p_{i+1}}$} & \multirow{-2}{*}{\lblKeep} \\

\bottomrule
\end{tabular}%
}% close \resizebox
\end{table}
\endgroup

\

When applying a linear reversible circuit on qubits $(i, i+1)$, we locally break the Bruhat decomposition by locally breaking the triangularity of $U_1$. 
For simplicity we explicitly show all $16$ possible cases in \cref{tab:rewriting-rules} (we excluded the SWAP gate as a potential operator to apply). 
It is always possible to recover a valid Bruhat decomposition by propagating the disturbance on $P$ and on $U_2$. The resulting effect on $P$ can only be a swap of its rows $i$ and $i+1$. 
If we give each qubit $j$ a label $p_j = k$ such that $P[j,k] = 1$, this means that a linear reversible operator acting on qubits $(i, i+1)$ can only swap the two labels $p_i, p_{i+1}$. 
Referring to \cref{tab:rewriting-rules} swapping two labels $p_i > p_{i+1}$ can always be achieved with either a SWAP$^+$ 
(case 14, when $U_1[i,i+1] = 1$) or a SWAP$^-$ gate (case 8, when $U_1[i,i+1]=0$). If two labels are already sorted we apply the identity gate. 

Therefore, the problem reformulates as sorting labels in a network of local comparators which locally sort two adjacent labels. 
It is well-known that it can be done with a sorting network of comparators of depth $n$, with a brickwork-based structure.

\bigskip

\begin{figure}
\widegraphic[scale=0.42]{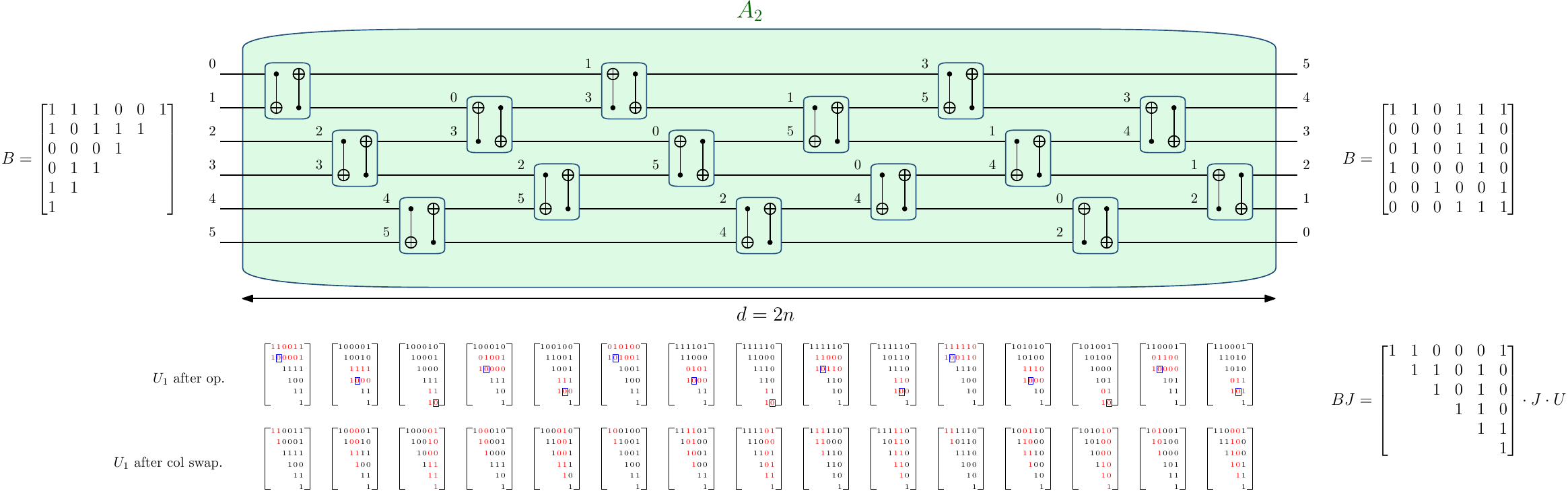}
\bigskip
\caption{Step by step description of the triangularization process with the example of \cref{fig::cnot_decomp}. 
  The process reads right to left. We start with a configuration of the labels, each box will swap the labels such that eventually they are sorted.
  Depending on the value of $U_1$, a SWAP$^+$ or a SWAP$^-$ gate is applied. We always want the entry highlighted in blue to be zero after having applied a SWAP$^{+/-}$ gate.}
  \label{fig::cnot_step_by_step}
\end{figure}

This proves that any operator can be made triangular with a depth-$n$ brickwork circuit of \{SWAP$^-$, SWAP$^+$, I$_2$\} gates. 
Equivalently, we can make our operator north-west triangular by doing the triangularization on $AJ$ where $J$ is the anti-identity matrix ($UJ$ with $U$ upper triangular is north-west triangular).
In \cref{fig::cnot_step_by_step} we give a step-by-step description of this process with the example of \cref{fig::cnot_decomp}.

\bigskip

To end the proof of \cref{thm::decomp}, we do not want to directly sort the labels but first we want to reach the worst configuration where $P = J$. 
Only in this case are we guaranteed that the resulting brickwork circuit for $\Atwo$ will be \{SWAP$^-$, SWAP$^+$\}-based (i.e., with no box being the identity) because one can easily verify that all boxes will need to 
swap the labels.
A single CNOT gate is always sufficient to ``unsort" two labels (cases 1 and 9 in \cref{tab:rewriting-rules}), and a brickwork circuit of depth $n$ is sufficient to unsort any initial configuration of labels. 
Therefore, this ensures that the unsorting process can be achieved with a maximum CNOT-depth $n$.

\

\paragraph{Summary.} Starting from a linear reversible operator $B$, we have shown that a \{CNOT\}-based brickwork circuit of depth at most $n$ can implement an 
operator $\Athree$ such that 

\[ \Athree \cdot B \cdot J \]

admits a Bruhat decomposition of the form 

\[ \Athree \cdot B \cdot J = U_1 \cdot J \cdot U_2. \]

where $J$ is the anti-identity matrix and represents the ``worst" case. 
Then we showed that with this particular case of the Bruhat decomposition, a \{SWAP$^-$, SWAP$^+$\}-based brickwork circuit of depth exactly $n$ can implement an operator $\Atwo$ such that 
\[ \Atwo \cdot \Athree \cdot B\] 
is north-west triangular. Finally, using step 2 of Kutin et al.'s construction, a \{SWAP, SWAP$^+$\}-based brickwork circuit of depth exactly $n$ can implement an operator $\Aone$ such that 
\[ \Aone \cdot \Atwo \cdot \Athree \cdot B = I. \] 

Equivalently, 
\[ B = \Athree^{-1} \cdot \Atwo^{-1} \cdot \Aone^{-1} \] 
where by inverse SWAP$^+$ becomes SWAP$^-$ and vice-versa. This ends the proof of \cref{thm::decomp}.

\clearpage
\subsection{Proof of \cref{thm::merge}}

\medskip

\hspace*{\parindent}We recall that we give in \cref{fig::rewriting_rules} the rewriting rules that establish 
equivalence between circuits, up to S-gate insertions.

\medskip

We need two lemmas to prove \cref{thm::merge}. For clarity the lemmas are presented for a fixed number of qubits ($6$ or $7$) but they generalize trivially to any number of qubits.
Both lemmas exhibit commutation properties of CZ circuits with a staircase of boxes, where a box can be anything in a specific set of operators.
The first lemma removes one qubit in the support of a CZ circuit after commutation.

\medskip

\begin{lemma}
  For any CZ circuit and any \{SWAP$^+$, SWAP$^-$, SWAP, CNOT$^{\downarrow}$\}-based ascending staircase,
\[  \includegraphics[scale=0.6]{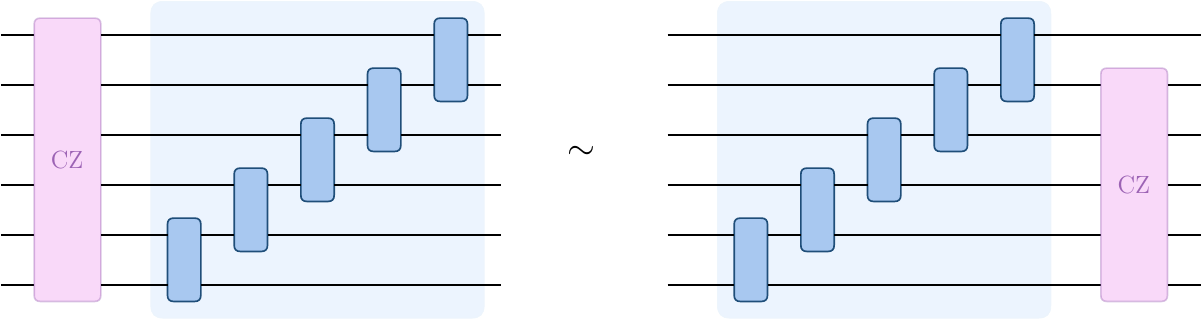} \]
\label{lemma::remove}
\end{lemma}
\vspace{-1cm}
\begin{proof}
First we commute the full CZ circuit to have it at the right of the staircase. We can ignore all CZ$_{i,j}, i,j \geq 1$.
All we need is to show that all CZ gates involving qubit 0 can be removed and replaced with suitable $S$ gates.
The idea is essentially to descend the stairs by inserting $S$ gates and adding CZ gates that do not concern qubit 0 until the CZ gate ``inside" the staircase encounters a box and can be absorbed. 
We show the process in the case of CZ$_{0,5}$ with a SWAP, a SWAP$^+$, a SWAP$^-$ gate and a CNOT$^{\downarrow}$ in the staircase. Then it should
be clear that the procedure generalizes to any CZ gate and any staircase. \\ \ \\ \ \\
\widegraphic[scale=0.55]{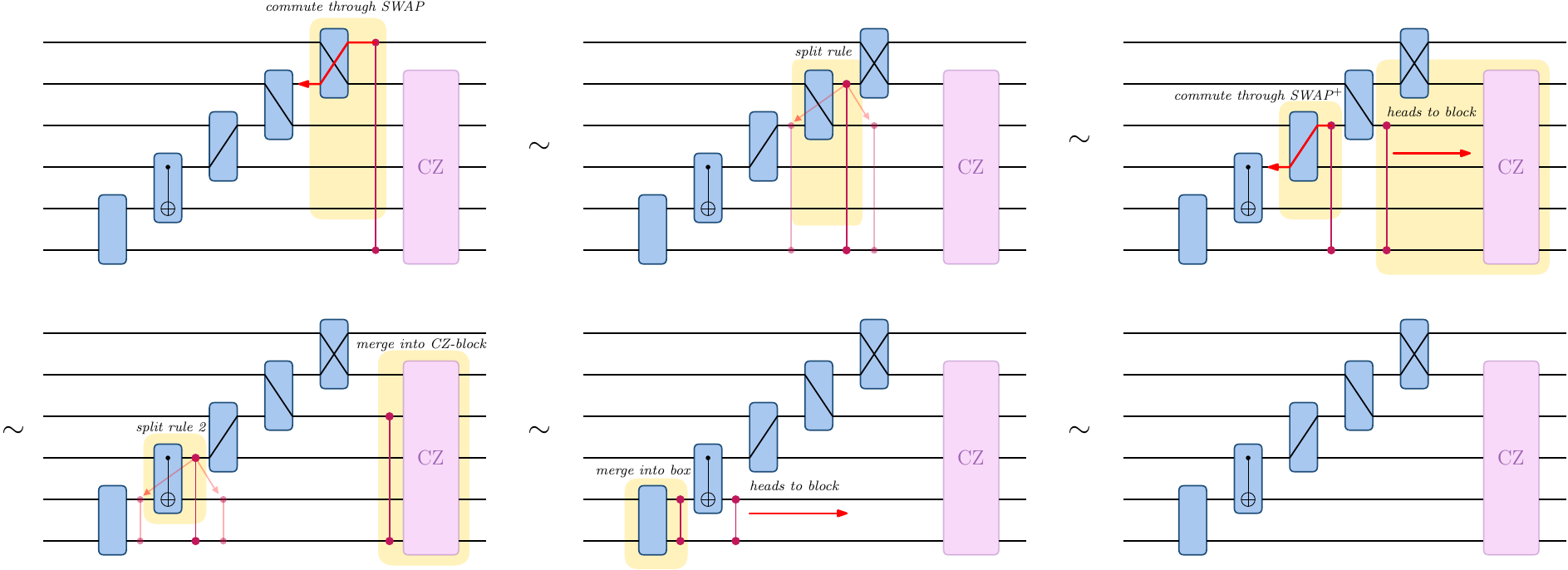}

\end{proof}

\clearpage
The second lemma is a direct consequence of \cref{lemma::remove}.  
It shows that a CZ circuit can commute with a staircase without changing the number of qubits in its support.

\begin{lemma}
  For any CZ circuit and any \{SWAP$^+$, SWAP$^-$, SWAP\}-based ascending staircase,
\[  \includegraphics[scale=0.6]{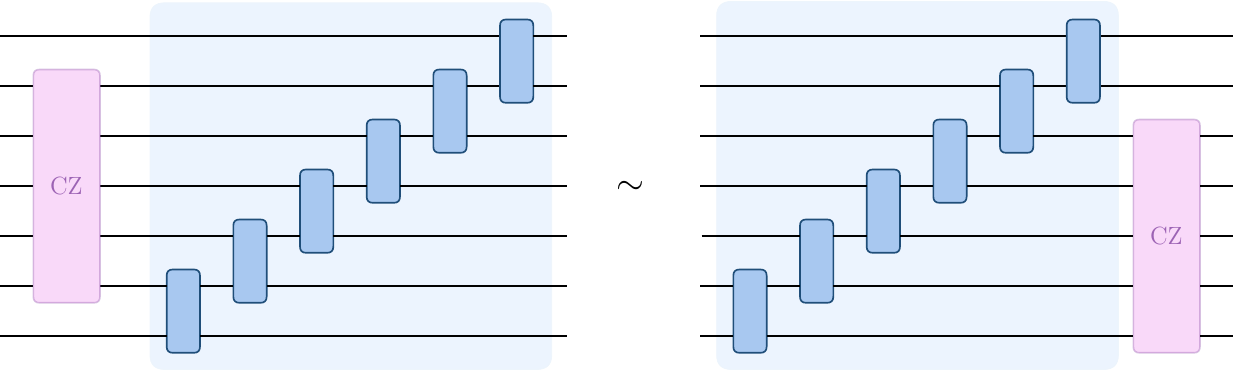} \]
The reciprocal identity is also true.
\label{lemma::commute}
\end{lemma}

\begin{proof}
This is a special case of \cref{lemma::remove} with no CZ involving the last qubit. 
For the reciprocal identity, we apply a mirrored version of \cref{lemma::remove}. The only 
subtlety is that we need to restrict the box to be in \{SWAP$^+$, SWAP$^-$, SWAP\} because a CNOT$^{\downarrow}$ gate
becomes a CNOT$^{\uparrow}$ in the mirrored version and \cref{lemma::remove} does not apply. 
\end{proof}

\begin{figure}
    \widegraphic[width=1.3\linewidth]{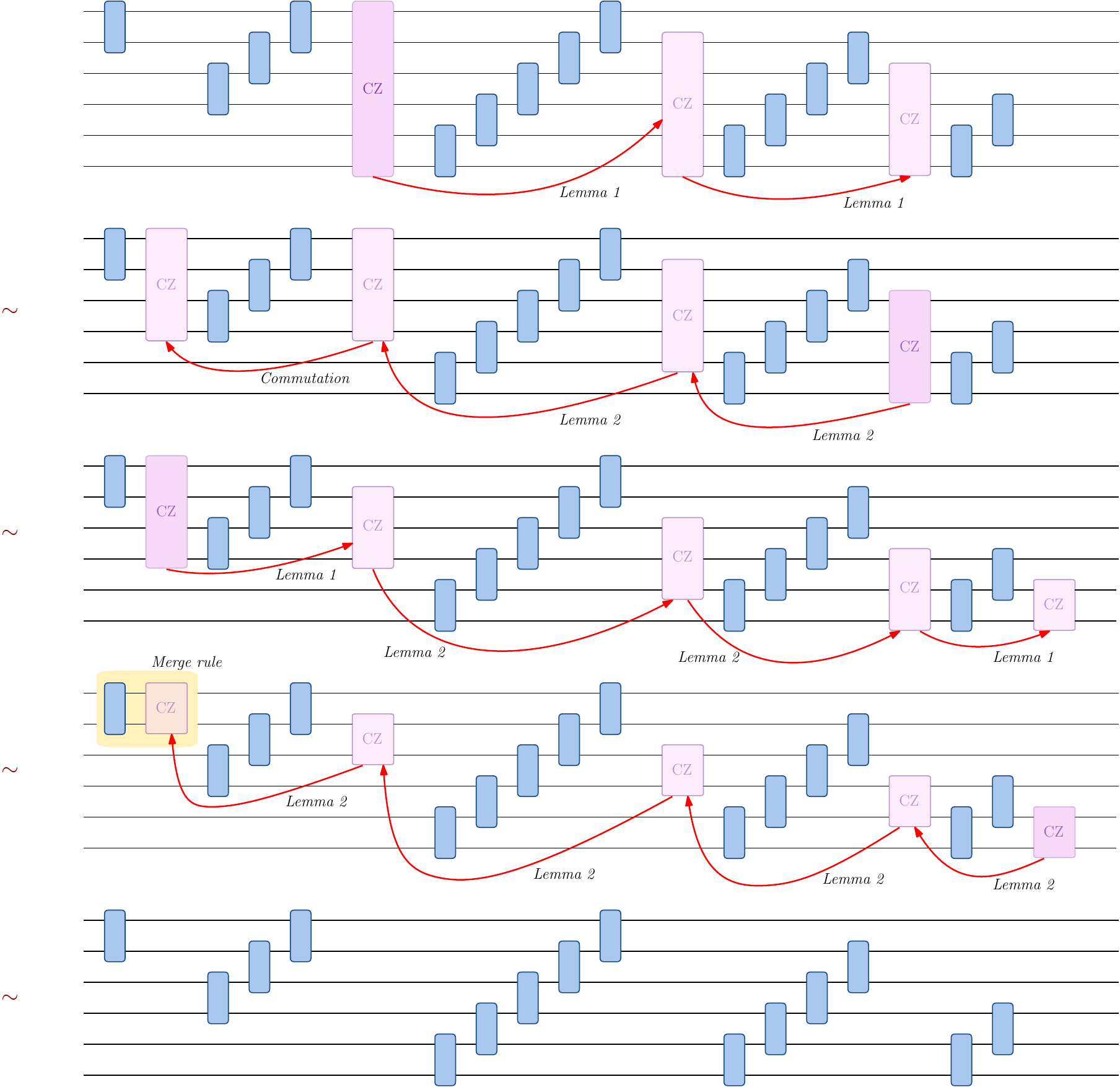}
    \bigskip
    \caption{Proof of \cref{thm::merge}. Each stair reduces the support of the CZ circuit by one qubit using \cref{lemma::remove}. \cref{lemma::commute} is used to move the CZ circuit without changing the number of qubits in its support.}
    \label{fig::proof_theorem_2}
\end{figure}

\paragraph{Proof of \cref{thm::merge}.} We can now prove \cref{thm::merge}. We illustrate it with an example on $6$ qubits.
First we rearrange a brickwork circuit of depth $n$ as a sequence of staircases
and we commute the CZ circuit to place it in the middle of the circuit as follows: 
\begin{center}
\widegraphic[scale=0.55]{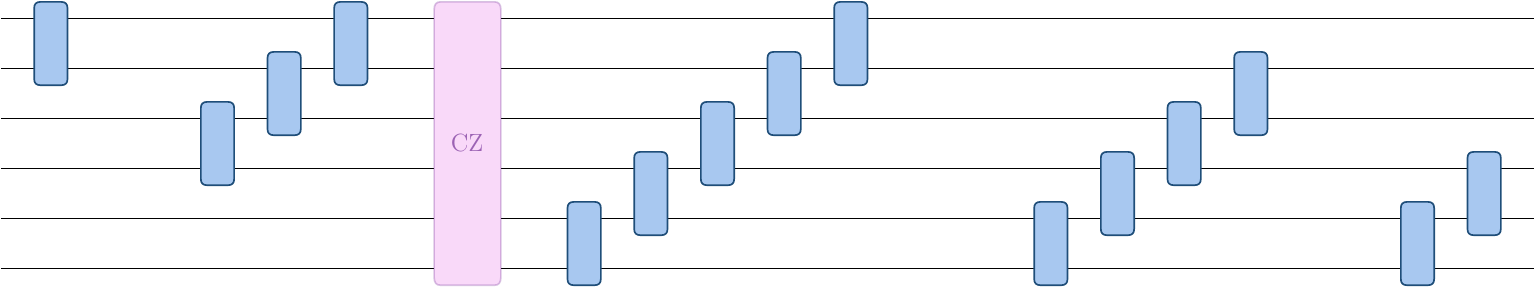}
\end{center}
\ \\
Then by applying \cref{lemma::remove,lemma::commute} we move the CZ circuit around, back and forth, to reduce the number of qubits in the support until this number becomes 0. The process is shown in \cref{fig::proof_theorem_2}. 

\medskip 
The proof generalizes to any number of qubits. A depth-$n$ brickwork circuit can always be rearranged into $n-1$ staircases of distinct lengths 
$1,\hdots,n-1$. The parity of $n$ only affects their relative positions. Starting with the longest staircase and proceeding in decreasing order of length, \cref{lemma::remove} allows us to remove one qubit from the support at each step, while \cref{lemma::commute} allows us to move the CZ circuit between successive staircases.

\clearpage
\subsection{Practical results}\label{sec:practical1}
\medskip

The residual CNOT circuit $\Athree$ in \cref{thm::decomp} yields an operator of the form 
\[ \Athree \cdot B \cdot J = U_1 \cdot J \cdot U_2. \]

Equivalently, we want to reach a UL decomposition on $\Athree \cdot B = UL$. 
It is well-known that this can be achieved with $\Athree = P$ where $P$ is a permutation matrix. \\
This gives the following corollary of \cref{thm::main_result_operator}: 

\begin{theorem}
    Any n-qubit Clifford operator can be implemented in CNOT-depth at most $5n$ on an LNN architecture up to a qubit permutation. 
\end{theorem}

\begin{figure}[htp!]
\center
\includegraphics[scale=0.7]{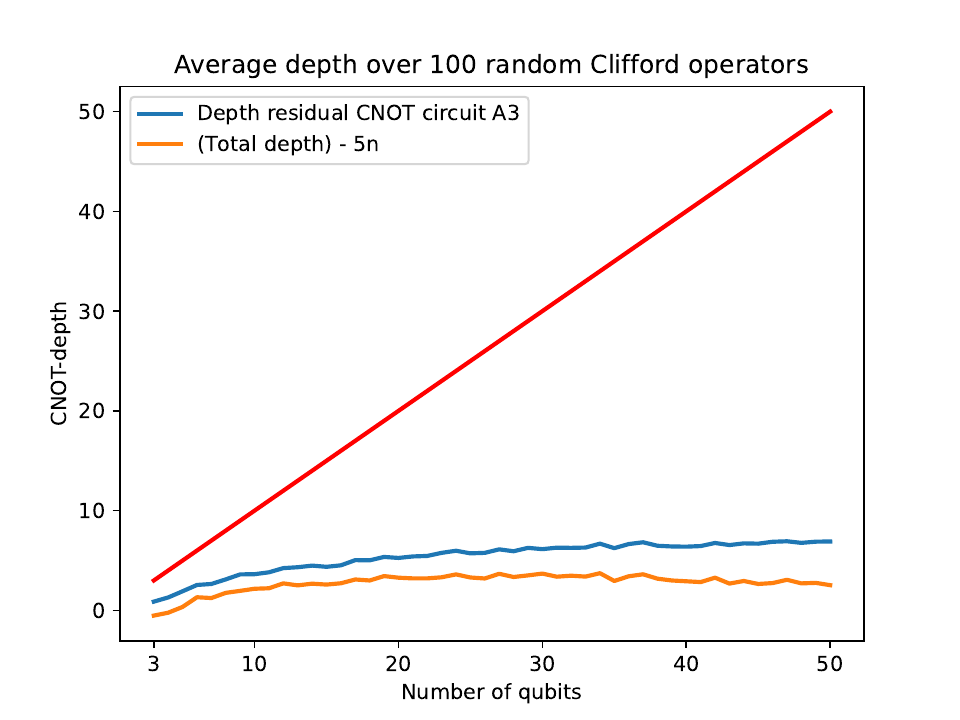}
\caption{Depth of the residual circuit $\Athree$ and the deviation of the total depth with $5n$. On random instances, the residual depth grows very slowly with the number of qubits. As a result, combined with the fact that the depth of $\Aone$ is not always $3n$ but slightly less, the total CNOT-depth
is close to $5n$.}
\label{fig::average_depth_clifford}
\end{figure}

\paragraph{Depth of $A_3$ on practical examples.} A north-west triangular operator $B = U \cdot J$ starts in the Bruhat configuration $B \cdot J = U \cdot I \cdot I$
and reaching $J$ from $I$ requires maximal depth. 
Hence, there exist operators for which the maximum depth $n$ for $\Athree$ is reached, but what depth can we expect to reach on average? 
We computed the average depth of $\Athree$ and the total depth over $100$ uniformly random Clifford operators on $3$ to $50$ qubits, sampled using the algorithm of Bravyi and Maslov \cite{DBLP:journals/tit/BravyiM21} as implemented in Qiskit. The depth of $\Aone$ is upper bounded 
by $3n$ but may be only $2n$ deep on specific instances. Our goal is to evaluate both how far from $5n$ the total depth is due to the residual circuit, 
but also to what extent the depth of $\Aone$ is far from $3n$ and therefore "compensates" for the extra depth introduced by $\Athree$.
The results are given in \cref{fig::average_depth_clifford}. The residual depths are close to constant such that, in practice, the depths are
always close to $5n$.

\clearpage

\section{Stabilizer state preparation in depth $n+\ceil{n/2}+3$} \label{sec::stabilizer}

\bigskip 
\hspace*{\parindent}It is well-known that stabilizer states are local Clifford equivalent to \textit{graph states}. 
They correspond to stabilizer states whose tableau can be put under the form 
\[ \begin{bmatrix} G \\ I \end{bmatrix} \]

where, by the properties of the symplectic group, $G$ is symmetric and defines the adjacency matrix of our graph state $\ket{G}$.
Graph states can be trivially implemented with CZ gates as
\[ \ket{G} = \prod_{\substack{i<j\\G[i,j]=1}} CZ_{i,j} \cdot \ket{+}^{\otimes n} \]
but it does not respect the connectivity constraints. Our algorithm synthesizes graph states within the gate set \{CNOT+S\} with respect to the LNN connectivity.

\bigskip

\begin{figure}
\center
\includegraphics[scale=0.7]{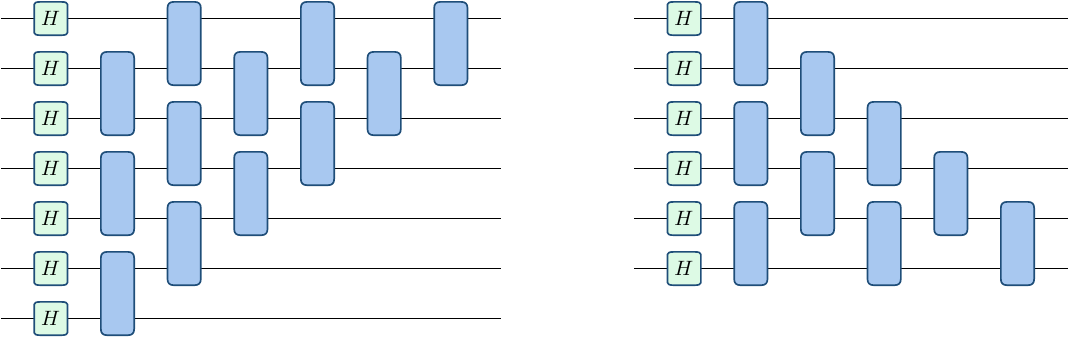}
\bigskip
\caption{Universal circuit structures for graph state preparation (illustrated with $6$ and $7$ qubits). 
For any graph state $\ket{G}$ and the two circuit structures in this figure, there exists a \{SWAP$^+$, SWAP$^-$, CNOT\}-based 
configuration of the boxes and suitable insertion of S gates such that the resulting circuit implements $\ket{G}$.
Both structures work with an odd and even number of qubits.}
\label{fig::graph_state_circuit}
\end{figure}

Our construction is done in three steps: 
\begin{enumerate}
  \item first, we show in \cref{subsec::triangular_gsp} that the triangular circuit structures given in \cref{fig::graph_state_circuit} are universal for $n$-qubit graph state preparation, they will be used to prepare graph states on $\ceil{n/2}$ and $\floor{n/2}$ qubits,
  \item then, we show in \cref{subsec::zero_bipartite} that a triangular circuit structure can always separate the graph into two disjoint graphs provided 
  that the bipartite matrix $B$ can be written $B = L_1 \cdot J_k \cdot L_2$ where $L_1$ and $L_2$ are invertible lower triangular and $J_k$ is zero except for a $k\times k$ anti-identity block in its top-right corner, with $k=\mathrm{rank}(B)$, it will be used to transform a graph state on $n$ qubits into two disjoint graph states on $\ceil{n/2}$ and $\floor{n/2}$ qubits,
  \item finally, in \cref{subsec::lnw} we discuss how to construct a residual brickwork circuit to get $B$ in the desired form.
\end{enumerate}

\

\begin{figure}
  \center
  \includegraphics[scale=0.8]{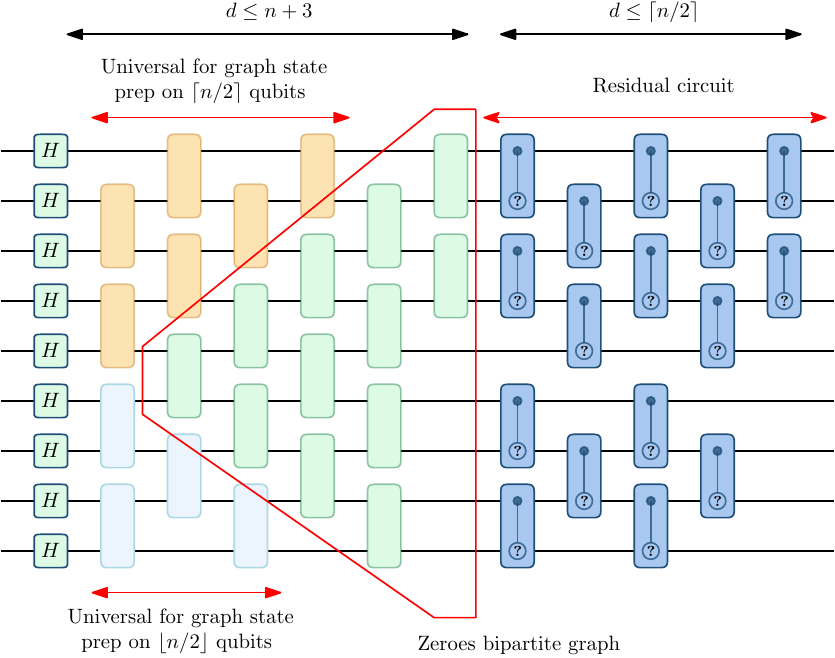}
  \bigskip
  \caption{Universal structure for graph state preparation (illustrated for $9$ qubits). Each box can be anything except a SWAP gate. 
  The boxes in the residual circuit can only be CNOT gates. The three steps of the construction are highlighted.}
  \label{fig::full_graph_state_circuit}
\end{figure}

Combining the three steps gives a valid normal form for implementing any graph state. An example on $9$ qubits is given in \cref{fig::full_graph_state_circuit}. 
One can check that the box-based circuit without the residual, given by the concatenation of the different triangular circuits, has $\ceil{n/2}+1$ layers. Each box is of CNOT-depth at most $2$ such that the total CNOT-depth is at most $2(\ceil{n/2}+1)$, which is at most
\[ n+3. \]

Then we will show that a CNOT circuit of depth at most $\ceil{n/2}$ is sufficient to reach the desired form of the graph state. This gives the main result of this section.

\begin{theorem}
Any $n$-qubit stabilizer state can be prepared in CNOT-depth at most $n + \ceil{n/2} + 3$ on an LNN architecture.
\end{theorem}

In practice, similar to the Clifford operator case, the residual circuit is usually much shallower. Notably, the $L_1 \cdot J_k L_2$ form can always be reached with a suitable permutation, hence the following corollary.

\begin{theorem}
Any $n$-qubit stabilizer state can be prepared in CNOT-depth at most $n + 3$ on an LNN architecture up to a qubit permutation.
\end{theorem}

\subsection{A triangular circuit for graph state preparation} \label{subsec::triangular_gsp}
\medskip
\begin{lemma}
For any CZ circuit, there exists a \{SWAP$^+$, SWAP$^-$, CNOT$^{\uparrow}$\}-based ascending staircase such that \\ \ \\
\includegraphics[scale=0.6]{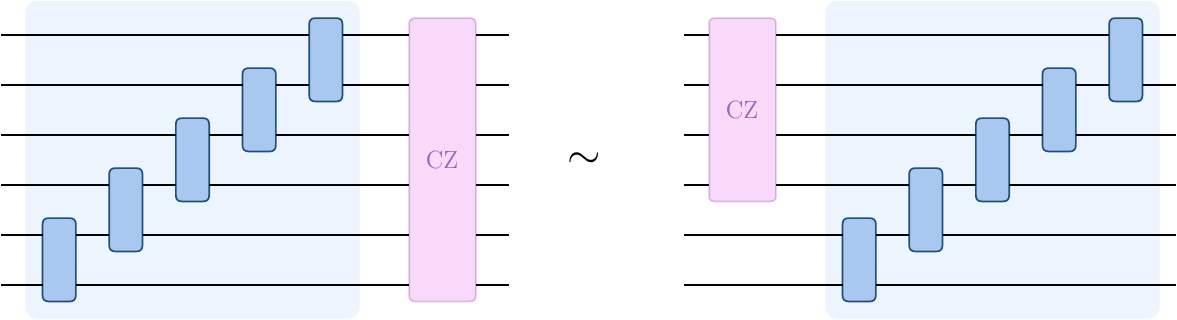}
\label{lemma::desentangle}
\end{lemma}

\medskip

Contrary to \cref{lemma::remove} where we do not have the choice of the CNOT circuit in the staircase, we can remove
two qubits simultaneously from the CZ block by choosing carefully what gates to put in the boxes.

\medskip

\begin{proof}
First we choose the gates in the boxes to remove all CZ involving the last qubit. 
When applying a box between qubit $i$ and $i+1$ there are three cases: 
\begin{itemize}
  \item \underline{Case 1}: there is no CZ between qubit $n$ and qubit $i$, then apply a CNOT$^{\uparrow}$ gate,
  \item \underline{Case 2}: there is a CZ between qubit $n$ and qubit $i$, but no CZ between qubit $n$ and qubit $i+1$, then apply a SWAP$^+$ gate,
  \item \underline{Case 3}: there is a CZ between qubit $n$ and qubit $i$, and between qubit $n$ and qubit $i+1$, then apply a SWAP$^-$ gate.
\end{itemize}

\medskip

With this choice, one can see that each box acting on $(i,i+1)$ necessarily removes the potential CZ between qubit $n$ and qubit $i$. 
When there is no CZ to remove we still apply a CNOT gate to ensure that we can apply \cref{lemma::remove}. We show the elimination process with an example. 
A ``?" highlights the fact that the box is still unspecified.

\bigskip
\bigskip

\noindent\makebox[\linewidth][c]{%
    \includegraphics[scale=0.55]{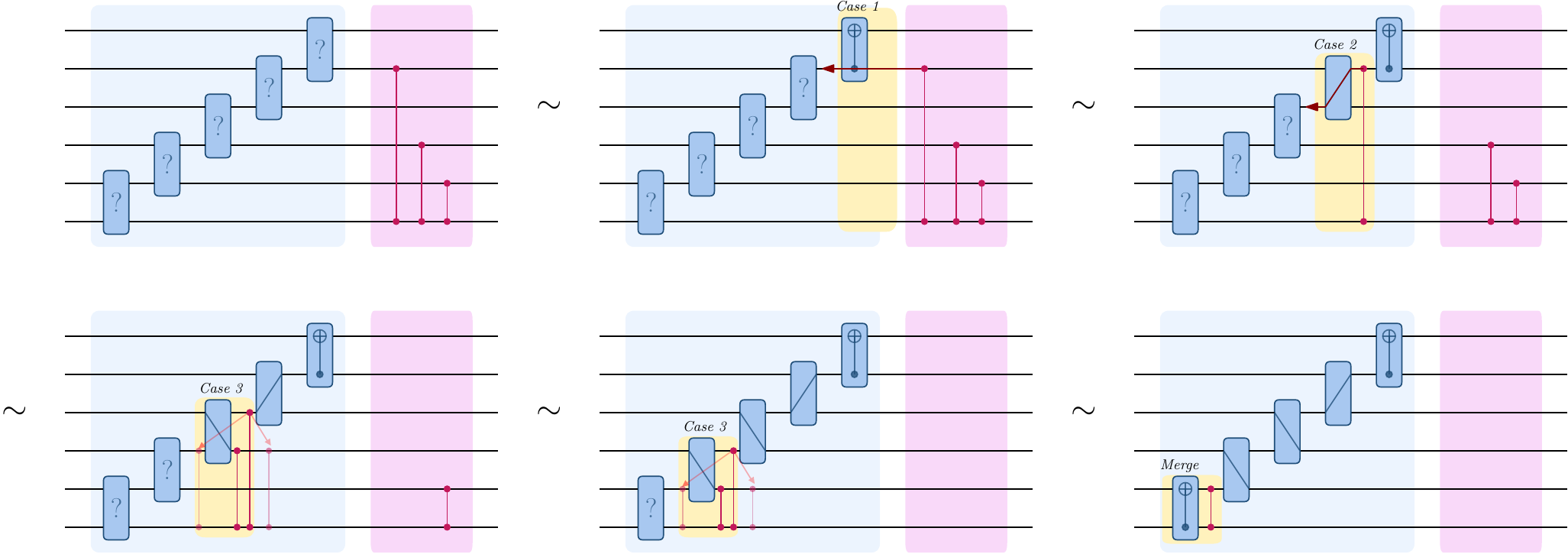}%
}

\par\medskip
\noindent\begin{minipage}{\linewidth}
We end up with the configuration
\begin{center}
  \includegraphics[scale=0.6]{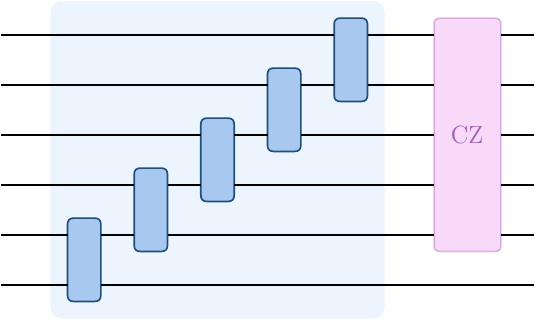}
\end{center}
for which a mirrored version of \cref{lemma::remove} applies. This ends the proof.
\end{minipage}\par

\end{proof}

\begin{theorem}
The circuit structures given in \cref{fig::graph_state_circuit} are universal for graph state preparation.
\label{thm::triangular_state_prep}
\end{theorem}

\begin{figure}[!t]
    \widegraphic[width=1.2\linewidth]{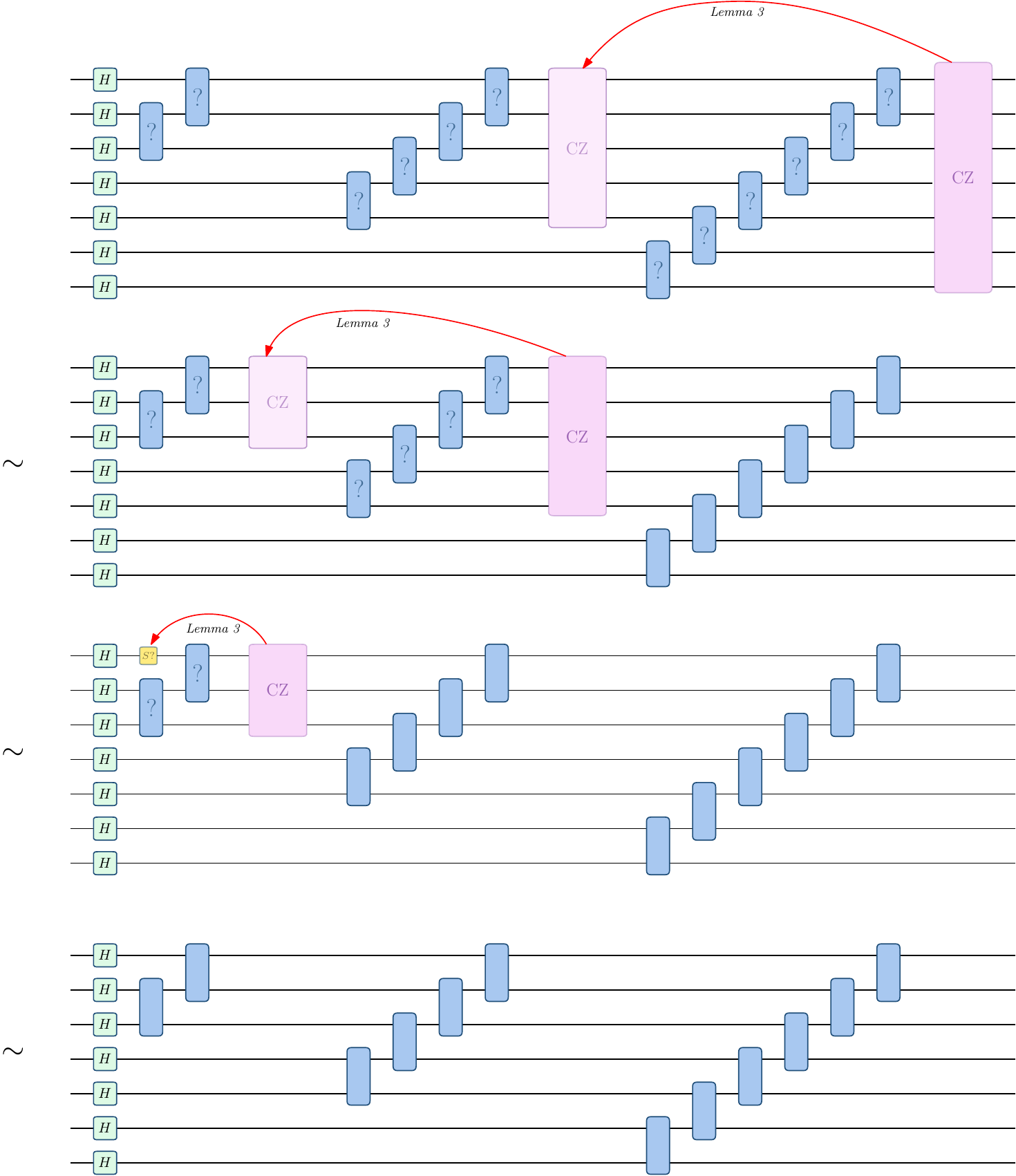}
    \bigskip
    \bigskip
    \caption{Proof of \cref{thm::triangular_state_prep}. Each staircase can disentangle two qubits from the CZ circuit with \cref{lemma::desentangle}. The last CZ circuit on $1$ qubit can only be an S gate (or just nothing) and does not count in the CNOT-depth.}    
    \label{fig::theorem_triangular_graph_state_proof}
\end{figure}

\begin{proof}

We illustrate our proof with the structure on $7$ qubits in \cref{fig::graph_state_circuit}. \\
\begin{minipage}{\linewidth} 
The most common circuit for preparing $\ket{G}$ is \\ \ \\
\begin{center}
\includegraphics[scale=0.75]{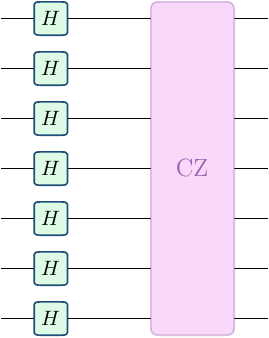}
\end{center}
where there is $CZ_{i,j}$ if $G[i,j] = 1$.
\end{minipage}
Note that any CNOT circuit acts trivially on the state $\ket{+}^{\otimes n}$. Therefore we are free to insert any CNOT circuit between the 
Hadamard gates and the CZ circuit. Notably, we can insert the desired circuit structure with unspecified boxes. Here, this gives \\ \ \\
\begin{center}
\includegraphics[scale=0.75]{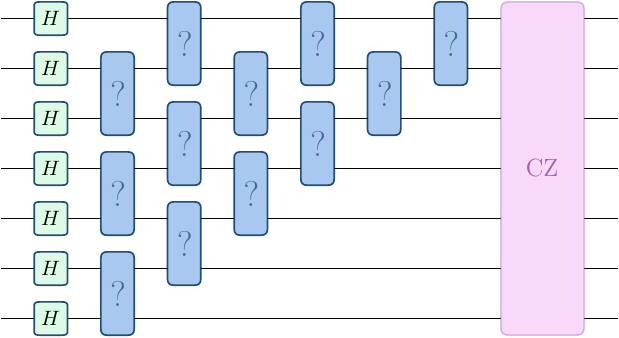}
\end{center}

Then we can apply \cref{lemma::desentangle} (or a mirrored version of it) successively on every staircase. This will fix the value of the boxes and remove two qubits every time from the CZ circuit
until the CZ circuit is completely absorbed by the circuit structure. The process is detailed in \cref{fig::theorem_triangular_graph_state_proof}. 
\end{proof}

\subsection{Rank reduction of bipartite graph} \label{subsec::zero_bipartite}

\par\medskip
\begin{minipage}{\linewidth} 
\hspace*{\parindent}In this section, we manipulate rank-1 CZ circuits between two disjoint subsets of qubits. We introduce the following graphical notation for a rank-1 CZ circuit: \ \\ 
\begin{center}
\includegraphics[scale=0.8]{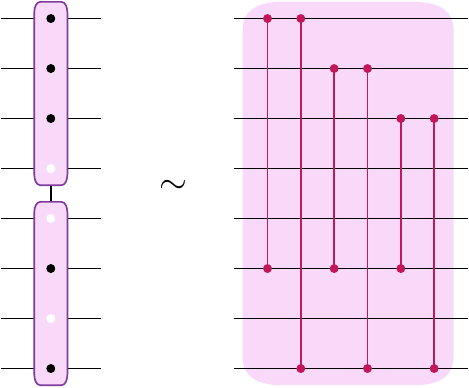}
\end{center} \par

where it should be clear that a black dot indicates that the qubit
is in the support of the rank-1 circuit, white dot otherwise. A mixed dot is used to indicate that both colors are possible.
\end{minipage}

\par\bigskip\noindent
\begin{minipage}{\linewidth} 
The following split rule applies: \bigskip
\begin{center}
\includegraphics[scale=0.8]{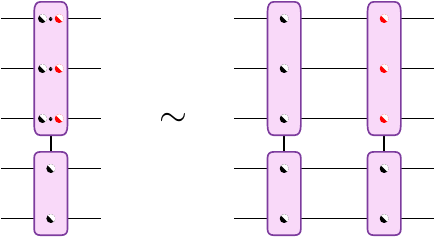}
\end{center}
\ \\
\end{minipage} \par

\par\medskip\noindent
\begin{minipage}{\linewidth} 
and it should be clear that you can rewrite two rank-1 CZ circuits as: \bigskip
\begin{center} 
\includegraphics[scale=0.9]{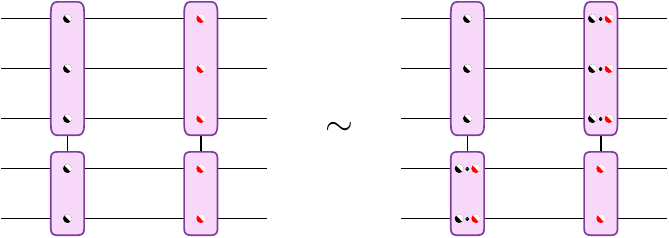}
\end{center} 
\ \\
\end{minipage} \par

\par\bigskip\noindent
\begin{minipage}{\linewidth} 
The commutation with a SWAP$^-$ gate only introduces CZ circuits on both subsets. Notably the supports of the rank-1 are unchanged. 
\begin{center}
\includegraphics[scale=0.7]{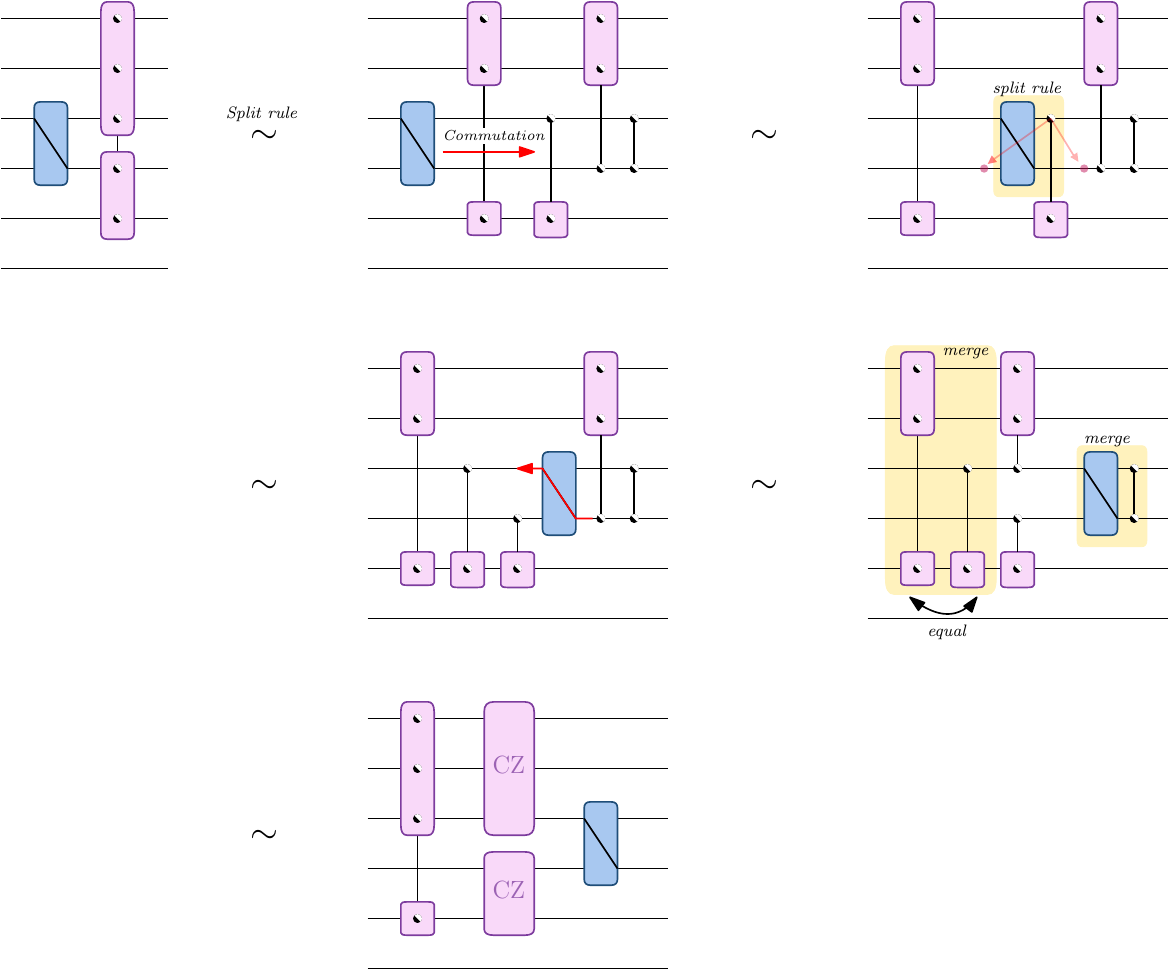}
\end{center}
\end{minipage} \par

\bigskip \bigskip
\noindent Our first result reduces the support of a rank-1 CZ circuit to one qubit on one side.
\begin{lemma}
  For an arbitrary nontrivial rank-1 CZ circuit, there exists a \{SWAP$^+$, SWAP$^-$, CNOT$^{\uparrow}$\}-based staircase
  such that:
\par\medskip
{\centering
  \includegraphics[scale=0.8]{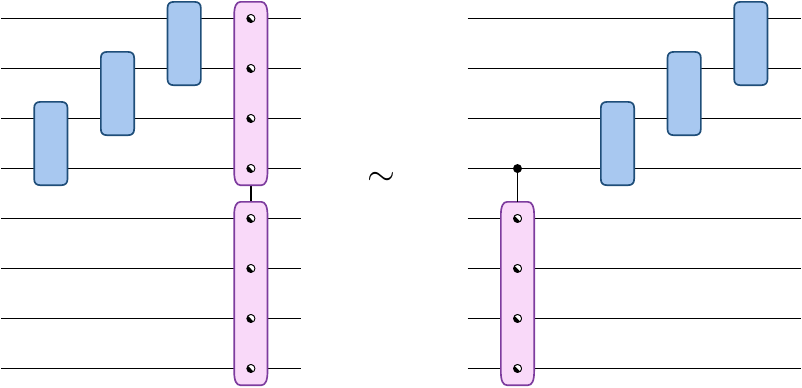}
\par}
\label{lemma::lemma_3_revisited}
\end{lemma}

\begin{proof}
Apply the construction of \cref{lemma::desentangle} without the last box and with the second subset in place of the last qubit. The last CZ (merged in the proof but not here) corresponds to a rank-1 CZ circuit controlled by only one qubit in the first subset.
\end{proof}

\par\bigskip\noindent
\begin{minipage}{\linewidth} 
The main concept of the proof is to manipulate rank-1 CZ circuits which are triangular. If the bipartite matrix $B$ can be written $B = L_1 \cdot J_k \cdot L_2$, the corresponding CZ circuit for a rank-3 $B$ is of the form \\
\begin{center}  
\includegraphics[scale=0.9]{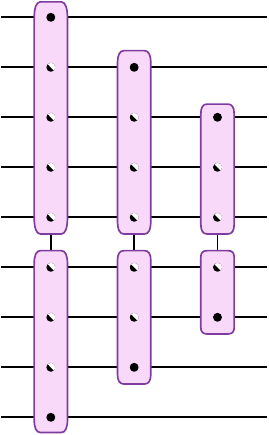}
\end{center} 
\end{minipage} \par
\bigskip \bigskip
Once we get these special rank-1 CZ circuits with only one control on one of the subsets, we show how to get rid of them with a staircase and a triangular structure of rank-1 CZ circuits. 

\begin{lemma} For any \{SWAP$^+$, SWAP$^-$, CNOT$^{\uparrow}$\}-based staircase: \\ \\
    \begin{center}
    \includegraphics[scale=0.6]{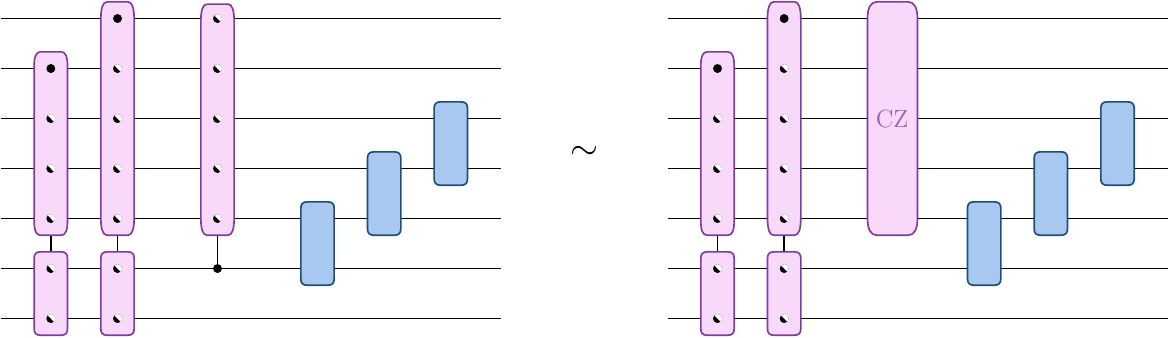}
    \end{center}
    \bigskip
    \label{lemma::lemma_x}
\end{lemma}

\begin{proof}
    The proof removes the support of the rank-1 CZ circuit with two different techniques: 
    \begin{itemize}
        \item we rely on the triangular structure of the remaining rank-1 CZ circuits to zero the support on the qubits that are not touched by the staircase,  
        \item then we use a version of \cref{lemma::remove} to zero the support on the qubits of the staircase. More specifically we use the mirrored version of the procedure in the proof.
    \end{itemize}
    \ \\
    \begin{minipage}{\linewidth}
    This gives: \\ \ \\
    \widegraphic[scale=0.5]{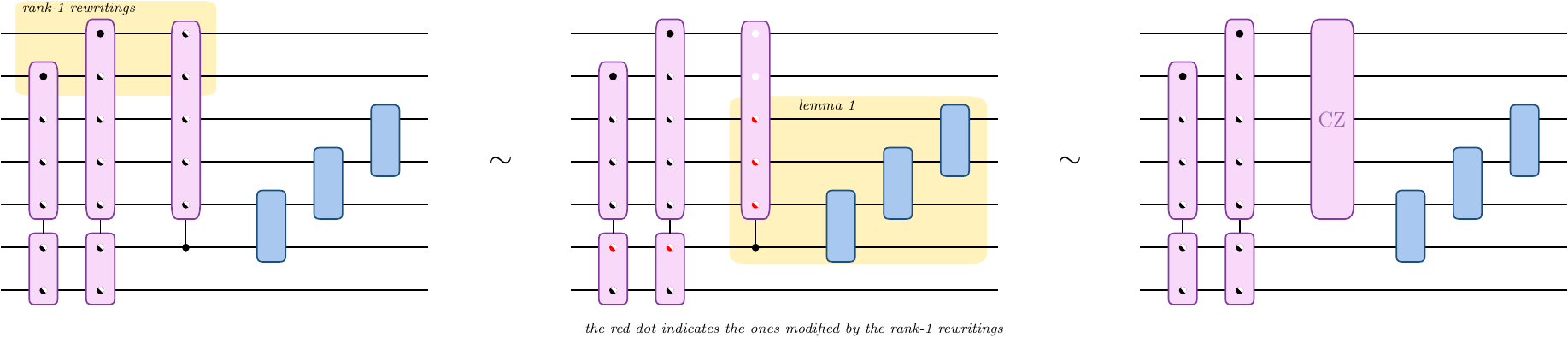}
    \end{minipage}
\end{proof}

\bigskip

We now have all we need to show how to ``commute and remove" two rank-1 circuits with two joining staircases.

\bigskip
\begin{lemma}
For any bipartite $\CZ$ circuit in $L_1 \cdot J_k \cdot L_2$ form and any two arbitrary $\CZ$ circuits on the two disjoint subsets of qubits, there exist two joining $\{\SWAP^+, \SWAP^-, \CNOT\}$-based staircases such that
\bigskip 
    \widegraphic[scale=0.6]{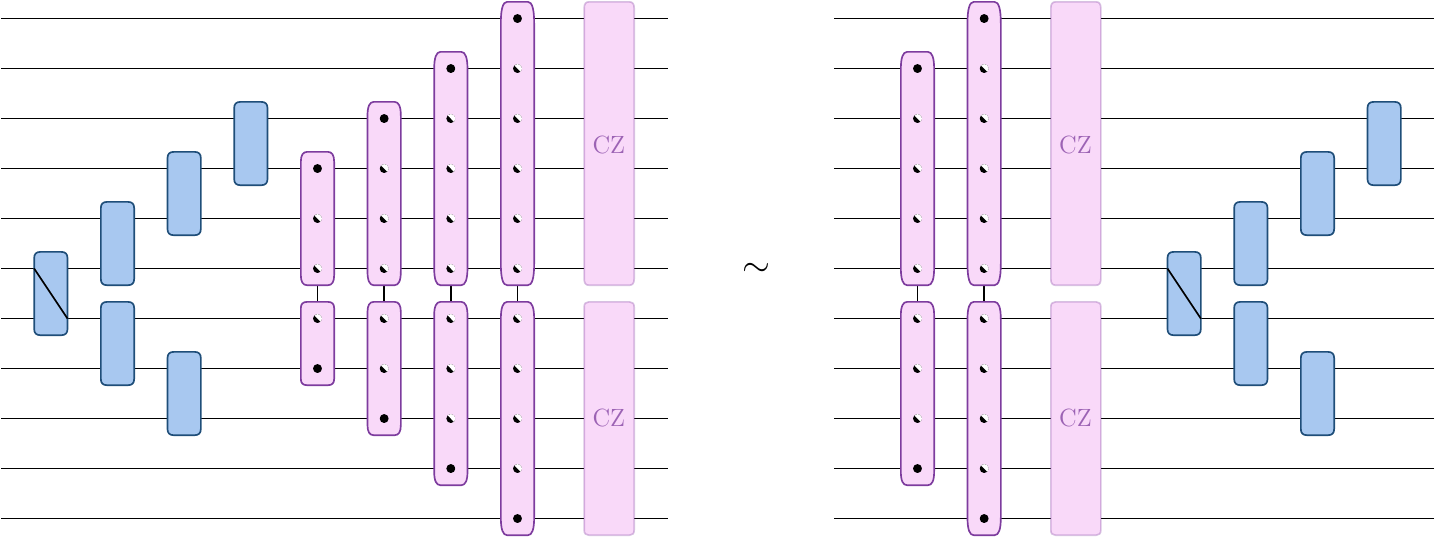}
    \label{lemma::commute_and_remove}
\end{lemma}

\begin{figure}
    \vspace*{-2.5cm}
    \widegraphic[width=1.2\linewidth]{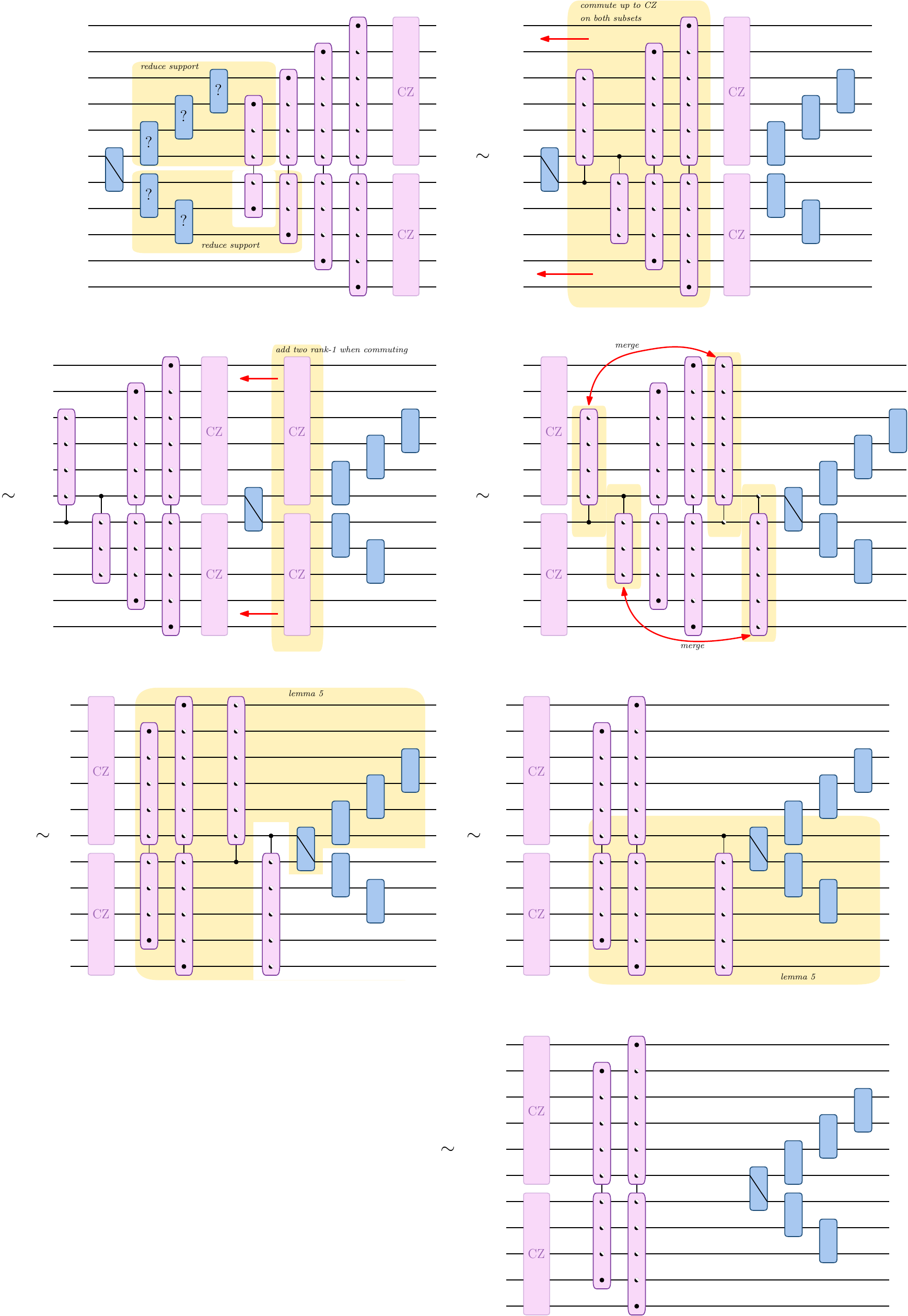}
    \bigskip
    \caption{Proof of \cref{lemma::commute_and_remove}. See the main text for further explanations.}
    \label{fig::zeroing_bipartite_proof}
\end{figure}

\begin{proof} 
First, we specify the boxes to reduce the support of two rank-1 CZ circuits. We commute the rank-1 CZ circuits with the SWAP$^{-}$ gate, this will introduce extra CZ circuits on each subset but it will not affect the number of rank-1 circuits and their support size. Then, commuting the CZ circuits on each subset introduces at most two additional rank-1 CZ circuits. Note that these new rank-1 CZ circuits only have one qubit as support on one subset, so that they can be merged with the previously commuted rank-1 CZ circuits. Finally, \cref{lemma::lemma_x} applies to remove those two rank-1 CZ circuits. Graphically, this is illustrated in \cref{fig::zeroing_bipartite_proof}. For odd $k$, we complete the decomposition with a zero outer product so that the terms can still be processed in pairs. The corresponding CZ circuit is empty and therefore remains unchanged under any choice of staircase in \cref{lemma::lemma_3_revisited}.

\medskip

Crucially, the remaining rank-1 CZ circuits keep their triangular structure, and the additional CZ circuits act independently on each subset. We are therefore left with an instance of the original problem with two fewer rank-1 CZ circuits.  
\end{proof}

\clearpage
\begin{theorem}
For any bipartite $\CZ$ circuit in $L_1 \cdot J_k \cdot L_2$ form and arbitrary CZ circuits on each subset, there exists a depth-$\ceil{n/2}$
\{SWAP$^+$, SWAP$^-$, CNOT\}-based circuit such that
\begin{center}
  \includegraphics[scale=0.5]{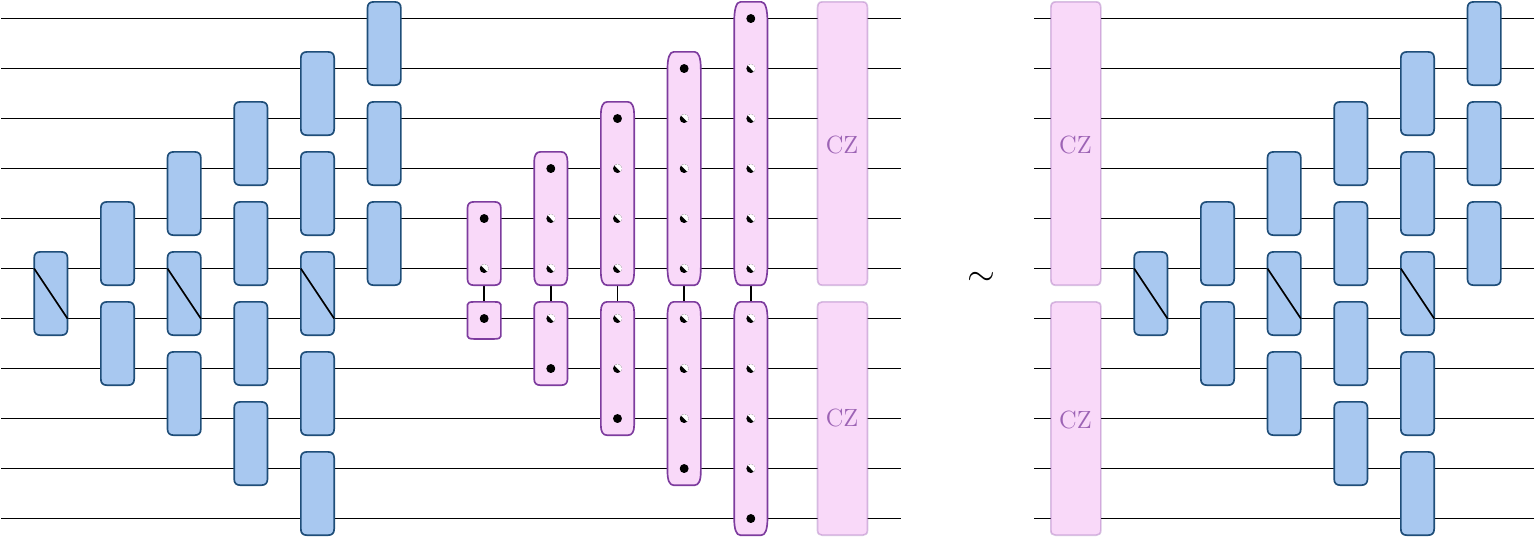}
\end{center} 
\label{thm::zeroing_bipartite_thm}
\end{theorem}

\begin{proof}
We repeatedly apply \cref{lemma::commute_and_remove} until no rank-1 CZ circuits remain.

\par\medskip
\noindent\makebox[\linewidth][c]{%
    \includegraphics[width=0.88\linewidth]
    {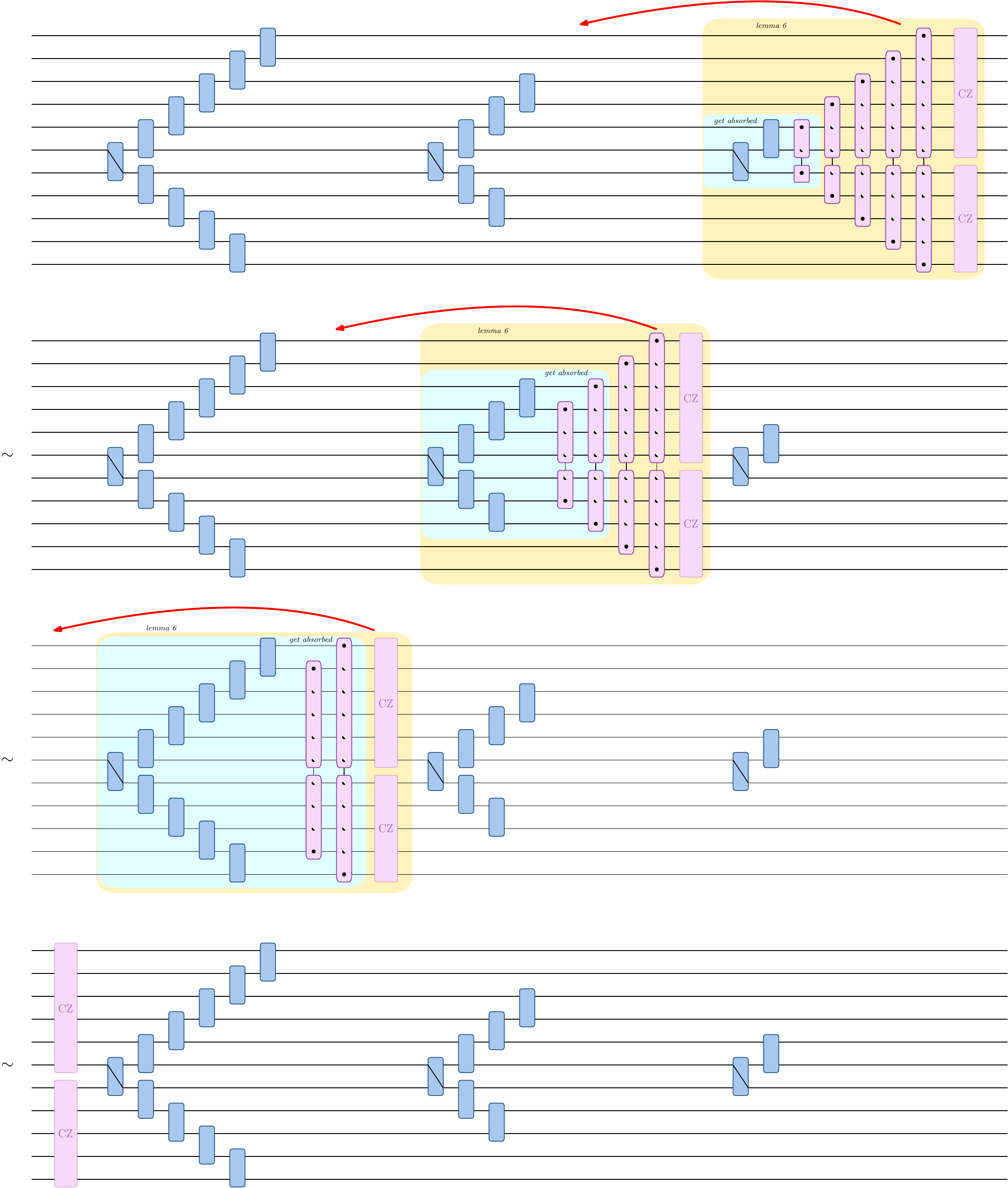}%
}
\end{proof}

\subsection{Reaching the $L_1 \cdot J_k \cdot L_2$ form} \label{subsec::lnw}

\bigskip

\hspace*{\parindent}With $m = \ceil{n/2}$, let $B = G[:m,m:]$ be the bipartite matrix. We want to apply a residual circuit such that $B = L_1 \cdot J_k \cdot L_2$. 
This is done with similar techniques to the Clifford operator case. First, start with the Bruhat decomposition of $B$
\[ B = L_1 \cdot P \cdot L_2 \]

where this time we choose lower triangular matrices. 
Such decomposition always exists even if $B$ is not square and not invertible. If $B$ is of rank $k$, then $P$ will
only have $k$ nonzero elements. The goal now is to reduce $P$ to 
\[ J_k \;=\;
  \begin{pNiceMatrix}
         &         &        &         &         &        & 1      \\
         &         &        &         &         & 1      &        \\
         &         &        &         & \iddots &        &        \\
         &         &        & 1       &         &        &        \\
         &         & 0      &         &         &        &        \\
         & \iddots &        &         &         &        &        \\
  0      &         &        &         &         &        &
  \CodeAfter
    \tikz \draw [
      decorate,
      decoration={brace, mirror, amplitude=6pt, raise=4pt},
      thick
    ]
      (1-7.north east) -- (4-4.south west)
      node [midway, sloped, above=8pt] {$k$} ;
  \end{pNiceMatrix}. \]

\bigskip

Note that any CNOT circuit on the first $m$ qubits will act on the rows of $B$. Any CNOT circuit on
the last $n-m$ qubits will act on the columns of $B$. Following the same rules as in \cref{tab:rewriting-rules}, 
we can modify $P$ with elementary row swaps AND elementary column swaps. 

\bigskip

First we can apply a CNOT circuit on the first $m$ qubits to
move all $k$ nonzero rows on the first $k$ rows of $P$. All we need to do is swap nonzero rows with zero rows until they are all stacked at the top $k$ rows. 
One can check that swapping a nonzero row with a zero row can always be done with a CNOT cost of $1$.

\bigskip

Equivalently, we can assign label $j$ to row $i$ if $P[i,j] = 1$ and if no such element exists, we assign the value $-1$.  
Given an initial configuration of labels $p$ we want to reach a configuration 
\[ [p_0, p_1, \hdots, p_{k-1}, -1, -1, \hdots, -1] \]
where the $p_i$ are all distinct and in the set $[0,n-m-1]$ (they are not necessarily sorted). We can swap any label up with a $-1$ label with a CNOT cost of $1$ and a sorting network 
of depth $m$ is sufficient to reach one of the desired configurations.

\newpage

Then we do the same with a CNOT circuit on the last $n-m$ qubits to perform column swaps on $P$. Here, not only do we want to move the nonzero columns to the last 
$k$ columns but we also want to unsort the labels. Note that for a given linear reversible operator $C$ we have
\[ L_1 P L_2 C = (C^T U_2 P^T U_1 )^T \]
and when $P^T = J_k^T$ we have 
\[ (U_2 J_k^T U_1)^T = L_1 J_k L_2 \]
and we get the desired form. We recover the usual setup where we can sort and unsort labels on $P^T$ with row operations. Assign to each nonzero row of $P^T$ its 
usual label, but this time assign the label $m$ to the zero rows. We want to reach the configuration 
\[ [m, m, \hdots, k-1, k-2, \hdots, 1, 0]. \]
Unsorting two labels can be done with 1 CNOT, swapping any label down with an $m$ label can be done with a CNOT cost of $1$.

\bigskip

\begin{figure}[!b]
  \center
  \includegraphics[scale=0.6]{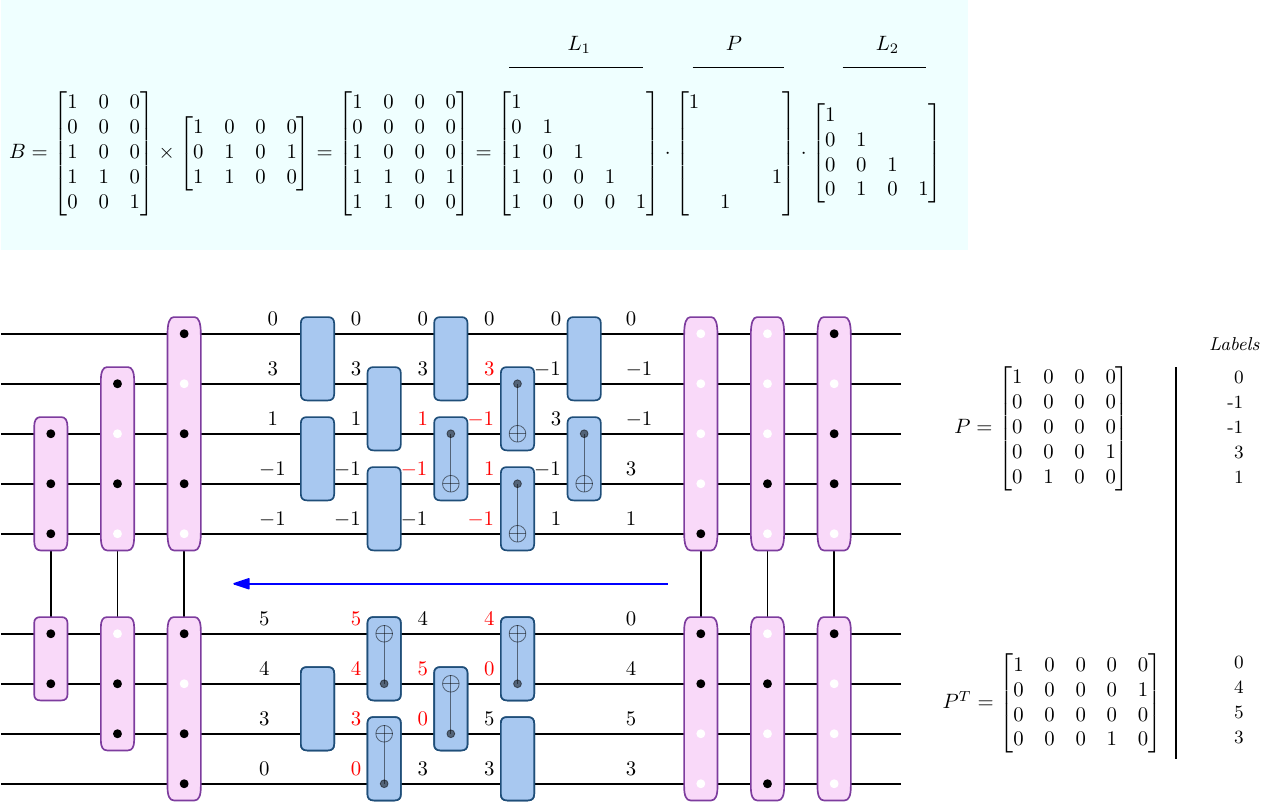}
  \medskip
  \caption{Circuit structure for the residual circuit to reach $L_1 \cdot J_k \cdot L_2$ form, illustrated with an example on $9$ qubits. 
  We start with an initial configuration of labels
  given by the matrices $P$ and $P^T$ of the Bruhat decomposition of the bipartite matrix $B$. 
  The choice of the CNOT gates is such that the labels are
  unsorted in the end. After commutation of the CZ circuit with the CNOT circuit, the bipartite matrix has the desired form. We start from one possible rank-3 decomposition of $B$ that naturally gives the desired triangular structure after commutation.}
  \label{fig::lnw}
\end{figure}

We give an example in \cref{fig::lnw}. Overall, we need two circuits of at most $m$ layers of CNOT that can be executed in parallel. The residual circuit therefore is of CNOT-depth at most $m = \ceil{n/2}$.

\clearpage
\subsection{One example and practical results}\label{sec:practical2}

\medskip

\begin{figure}
    \centering
    \vspace*{-2cm}
    \includegraphics[scale=0.235]{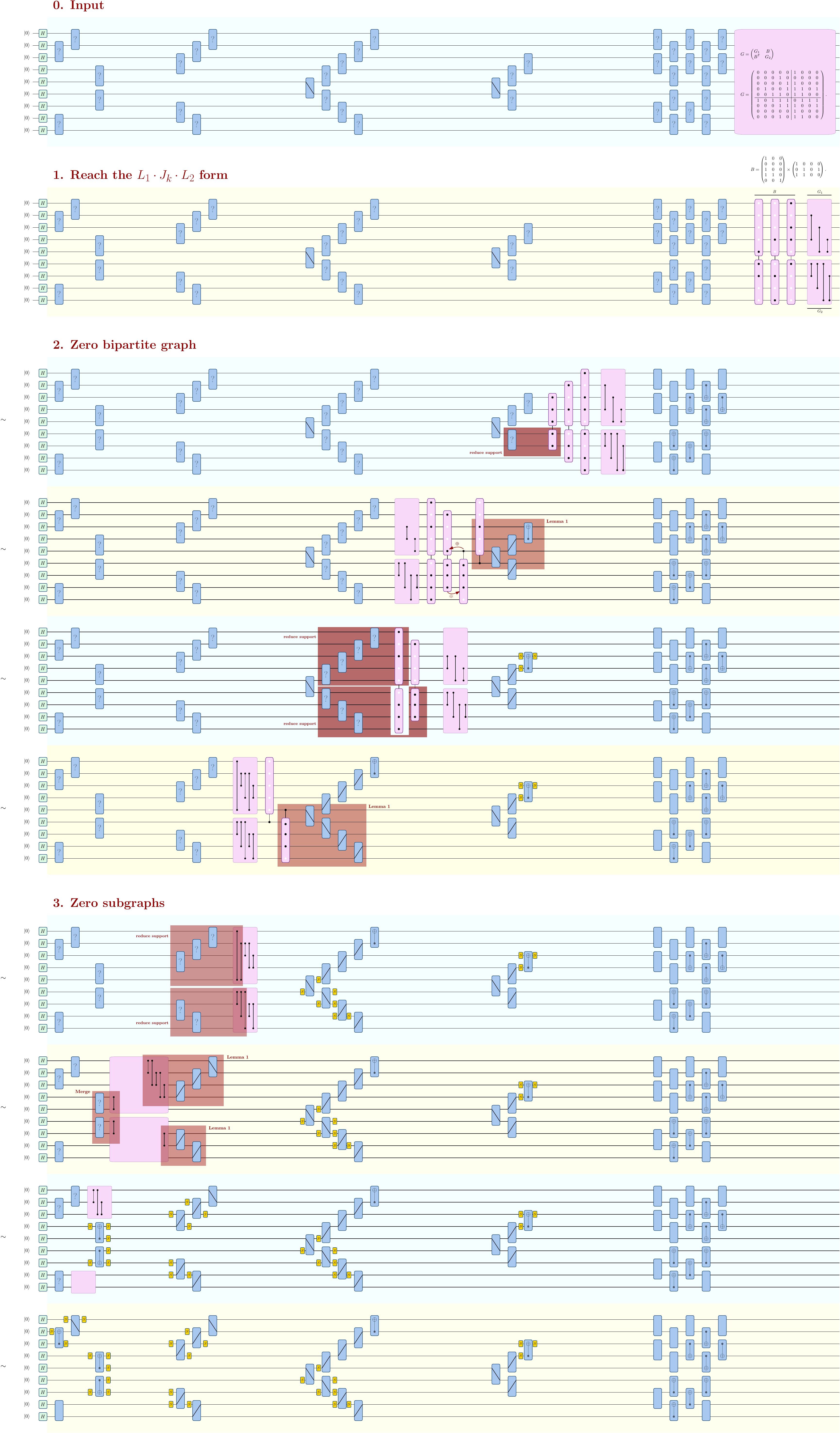}
    \caption{Full working example on a $9$-qubit graph state. }
    \label{fig:full_example}
\end{figure}

We provide a full working example in \cref{fig:full_example}.

\begin{figure}[!h]
    \centering
    \includegraphics[width=\linewidth]{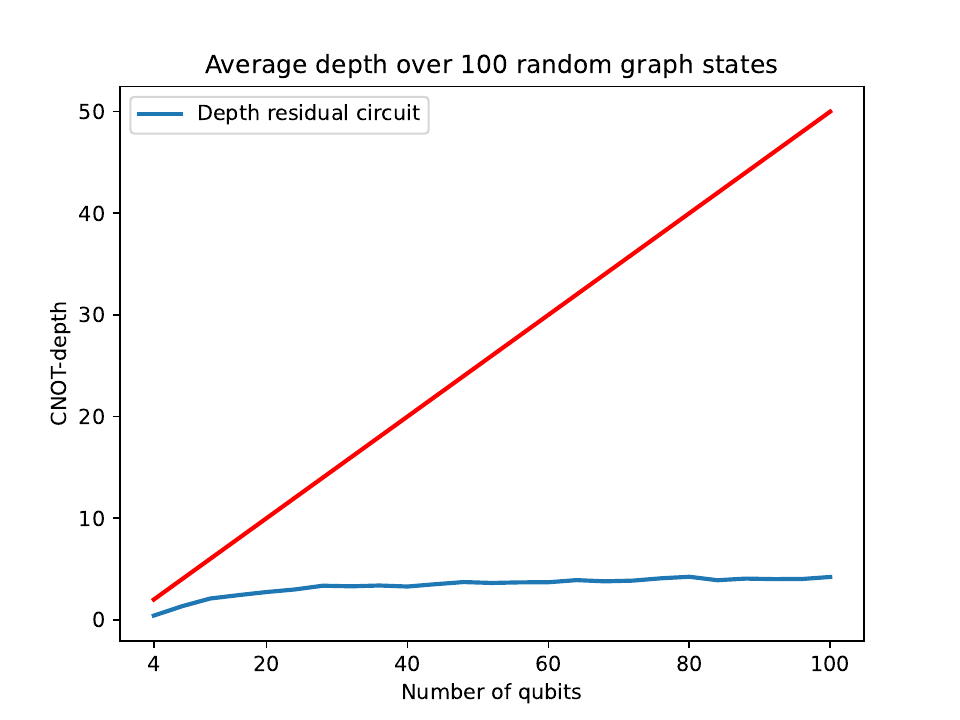}
    \caption{Depth of the residual circuit to reach the $L_1 \cdot J_k \cdot L_2$ form. On random instances, the residual depth grows very slowly with the number of qubits. As a result, the total CNOT-depth for preparing a random graph state is close to $n+3$.}
    \label{fig::average_depth_graph_state}
\end{figure}

\paragraph{Practical depth of the residual circuit.} Similarly to the Clifford circuits case, we compute the depth of the residual circuit on random graph states. The data over $100$ uniformly random graph states (i.e., with each edge of the underlying graph included independently with probability 1/2) for various qubit numbers are given in \cref{fig::average_depth_graph_state}. The observed residual depth is significantly smaller than the theoretical upper bound of $\ceil{n/2}$ and grows very slowly with $n$. 

As in the Clifford synthesis case, these results suggest that the cost of reaching the desired matrix form is small in practice. Interestingly, both constructions exhibit a similar behavior: although reaching the desired Bruhat configuration may require a linear-depth residual circuit in the worst case, its observed average depth grows very slowly with the number of qubits.

\clearpage
\section{Conclusion} \label{sec::conclusion}

\

We improved upper bounds on the CNOT-depth of Clifford synthesis and stabilizer state preparation on a linear nearest-neighbor architecture. For Clifford circuits, our construction illustrates the benefit of designing the CNOT structure to handle the CZ layers. Although our CNOT construction has depth $6n$, compared with the best known depth-$5n$ construction, it absorbs the CZ layers without additional depth, giving a better bound for the complete Clifford circuit. A natural open question is whether every Clifford operator can be synthesized on a line in depth $5n$, matching the best known result for CNOT circuits.

For stabilizer state preparation, we improve the depth by tailoring the CNOT structure to the target state. This contrasts with earlier constructions based on fixed CNOT structures for implementing arbitrary CZ circuits. To the best of our knowledge, our method is the first to exploit this adaptation for stabilizer state preparation on a restricted connectivity.

We plan to extend this approach to other connectivity graphs, using a block decomposition similar to the one developed for CNOT circuits in \cite{DBLP:journals/tqc/BrugiereM25}.

\section*{Acknowledgment} 

Various versions of Claude, GPT and Gemini were used to improve the manuscript.  \\
All the proofs are certified 100\% biological. \includegraphics[height=0.75cm]{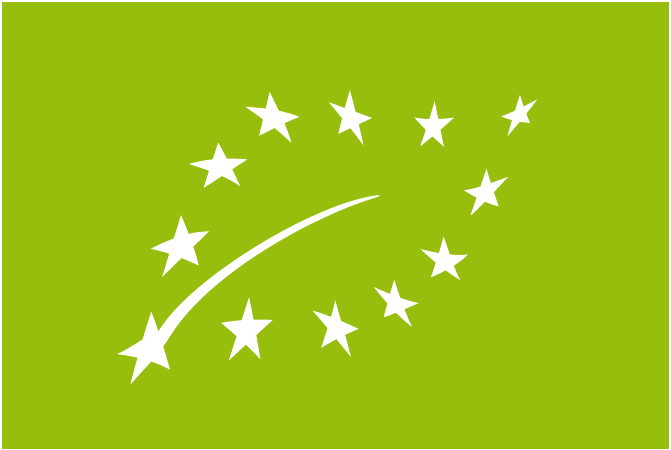}

\bibliographystyle{plain}
\bibliography{clifford_lnn}

\end{document}